\documentclass[11pt,a4paper]{article}
\usepackage[utf8]{inputenc}
\usepackage[T1]{fontenc}
\usepackage{lmodern,microtype}
\usepackage{graphicx,xcolor}
\usepackage{amsmath,amssymb,amsthm}
\usepackage{mathtools}

\usepackage{hyperref}\hypersetup{hidelinks}

\usepackage{enumitem}
\usepackage{geometry}

\newtheorem{df}{Definition}[section]
\newtheorem{example}{Example}[section]
\newtheorem{thm}{Theorem}[section]
\newtheorem{lemma}{Lemma}[section]

\newtheorem{cor}{Corollary}[section]

\newtheorem{prop}{Proposition}[section]

\newcommand{\later}{\succcurlyeq} %{\gtrsim}
{\par \medskip \noindent {\em Proof}}{\hspace*{\fill} $\square$\par% 
	\medskip\noindent}
\newcounter{P}         %Forderungen 
\newcounter{p}         %Forderungen 
\DeclareMathOperator{\spn}{span}

\usepackage{bm}

\usepackage{comment}
\usepackage{placeins}

\usepackage{fancyhdr}

\usepackage{caption}
\title{The Causal Geometry of Pairs of Spacelike Strings}
\author{
	Lucas T. Cardoso\thanks{E-mail: \texttt{lucas.cardoso@ufsm.br}}
	\\[6pt]
	{\small Coordenadoria Acadêmica,
		Universidade Federal de Santa Maria,}\\
	{\small 96503-205 Cachoeira do Sul, RS, Brasil}\\[12pt]
}
\date{}

\begin{document}
	\maketitle

\begin{abstract}
Two disjoint spacelike strings in Minkowski spacetime are causally
incomparable if each meets the causal past of the other. We prove that
incomparability persists under small perturbations of the endpoints and
directions if and only if the differences $q-p$ between points $p$ on
the first string and $q$ on the second include both a future-directed
and a past-directed timelike vector. These pairs form the common nonempty interior of the sets of
causally incomparable pairs and pairs admitting no spacelike separating
hyperplane. On this open set, causal factorization applied to the two
complete strings leaves the time-ordered product undetermined. We also determine when a prescribed causal order can be realized by a
single spacelike hyperplane. Suppose that $S'$ avoids the causal past of
$S$, and let $e,f$ be the respective unit directions of $S,S'$. A spacelike
hyperplane separates the strings strictly in this order if and only if
$\{sf-te:s,t\geq 0\}$ contains no nonzero past-directed causal vector.
Comparable pairs admitting no spacelike separator in either order form a
nonempty nowhere dense set and necessarily satisfy $e\cdot f=-1$.
\end{abstract}
	
	\tableofcontents

\section{Introduction}

For two distinct events in Minkowski spacetime, at least one of the two
possible time orders is compatible with causality. If $q$ lies outside the
causal past of $p$, a spacelike hyperplane can be drawn with $q$ strictly
above it and $p$ strictly below it. Now replace the events by two disjoint
spacelike strings $S$ and $S'$. Suppose that each point $q\in S'$ lies
outside the causal past of every point $p\in S$. For each choice of $p$
and $q$ we can still draw such a hyperplane. Can we choose one hyperplane
that works for all $p$ and $q$ simultaneously?

There is a second difficulty. Some disjoint strings admit no causal order
at all. As observed in earlier work with Mund and Várilly \cite{CardosoMundVarilly2018}, this
can happen on an open set of configurations. In the present work we
determine exactly which pairs remain incomparable under small changes of
their endpoints and directions. We also show that requiring separation
by a spacelike hyperplane gives precisely the same open region of failure,
although the two ordering criteria can disagree on individual pairs.

These questions arise in the Epstein--Glaser construction of time-ordered
products \cite{EpsteinGlaser1973,BrunettiFredenhagen2000}. For two bosonic point-localized interaction densities,
causal factorization gives
\[
 T\bigl(L(q)L(p)\bigr)=L(q)L(p)
 \qquad\text{for }q\notin\mathcal C^-(p),
\]
where $\mathcal C^-(p)$ denotes the closed causal past of $p$.
Interchanging $p$ and $q$ gives a second prescription. The two domains
cover all pairs of distinct points, and locality ensures agreement on
their overlap. More generally, once the lower orders have been
constructed, causal factorization determines the time-ordered product
away from the total diagonal. The remaining step is to extend distributions
across that diagonal.

In string-localized quantum field theory (sQFT), the localization region
of a field $\varphi(x,e)$ is a spacelike ray
\[
 S_{x,e}=x+[0,\infty)e,\qquad x\in\mathcal M,\qquad e^2=-1.
\]
Such regions arise in the construction of fields associated with
Wigner's massless infinite-spin representations \cite{MundSchroerYngvason2004,MundSchroerYngvason2006}. String localization
also permits the construction of covariant vector potentials on the
physical Hilbert space with improved short-distance behavior \cite{MundSchroerYngvason2006,MundOliveira2017}.
Further motivations come from the localization of charged sectors \cite{BuchholzFredenhagen1982}
and from Gauss' law in quantum electrodynamics \cite{MundRehrenSchroer2020}. In perturbation
theory, independence of the auxiliary string directions constrains the
admissible interactions \cite{MundOliveira2017,RehrenCardosoGass2024,RehrenSchroer2025}. Implementing this requirement calls for
time-ordered products of string-localized interaction densities.

For two disjoint strings we write $S'\later S$ if $S'$ avoids the causal
past of $S$. This is the relation of posteriority of \cite[Definition~2.1]{CardosoMundVarilly2018}.
We write $S'\succ S$ if a spacelike hyperplane places all of $S'$ strictly
above it and all of $S$ strictly below it. We call the strings
\emph{comparable} if the first relation holds in at least one orientation
and \emph{separable} if the second does. Incomparable strings have points
of $S'$ in both the causal future and the causal past of $S$.

For linear free fields, string chopping circumvents this difficulty \cite{CardosoMundVarilly2018}.
One decomposes the strings into pieces that admit suitable causal orders
and uses linearity to recover the time-ordered product outside the large
string diagonal. For a Wick monomial, a cut can leave one factor at the
original endpoint and another on the remaining tail. The endpoint and
the tail may require opposite orders relative to a second string
\cite[Sect.~4]{CardosoMundVarilly2018}. The argument for linear fields therefore does not carry
over directly to general Wick monomials.

The existence of an open set of incomparable pairs has a concrete
distributional consequence. Consider a numerical distribution prescribed
by causal factorization of the complete strings alone. If an extension
exists, adding any smooth function compactly supported in this open set
leaves the prescription unchanged. Such additions preserve the wavefront
set and, away from the spacetime diagonal, leave the scaling degree at
that diagonal unchanged. For point-localized fields, preservation of
finite scaling degree instead restricts the extension ambiguity in the
relative coordinates to a finite sum of derivatives of the delta
distribution, including the delta distribution itself \cite{EpsteinGlaser1973,BrunettiFredenhagen2000,Hormander1990}. How far
covariance, unitarity and string independence restrict the freedom left
by the complete-string prescription is a separate question.

This distinction is relevant to the microlocal analysis of Ga\ss   ~\cite{Gass2022}.
Under the hypotheses of that work, the wavefront sets of the propagators
after smearing in the string directions are contained in those of the
corresponding point-localized Feynman propagators. The propagators
constructed by string integration already use the causal ordering of
individual points along the strings \cite[Sect.~5.4]{Gass2022}. Our question concerns
what can be determined from the causal relations of the two complete
localization regions alone.

In ordinary affine separation~\cite[Sect.~11]{Rockafellar1970} the normal to a separating
hyperplane is unrestricted. Here it must be timelike, and the
unboundedness of the strings constrains its scalar products with both
directions. These constraints are conveniently expressed in terms of
the difference set.
For $S=S_{x,e}$ and $S'=S_{y,f}$ we have
\[
 \{q-p:p\in S,\ q\in S'\}=\Delta+C,\qquad
 \Delta=y-x,\qquad C=\{sf-te:s,t\geq0\}.
\]
The relation $S'\later S$ means that $\Delta+C$ avoids the closed past
causal cone. Theorem~\ref{oriented-separation} answers the opening question. Once $S'\later S$
holds, a single spacelike hyperplane realizes this order if and only if
$C$ contains no nonzero past-directed causal vector. In fact, the only
possible obstruction under this hypothesis is a past-directed null
direction. If $c\in C$ were past-directed timelike, then $\Delta+\lambda c$
would be past-directed timelike for all sufficiently large $\lambda$,
contrary to $S'\later S$. In particular, we show that even for two causally
disjoint spacelike strings, for which both geometric
time orderings are admissible, it may happen that
only one of them can be realized by a spacelike
separating hyperplane
(Example~\ref{asymmetric-separation}). Moreover,
allowing null separating hyperplanes does not, in
general, suffice to realize the other ordering by
strict separation. This phenomenon has no counterpart
in the causal ordering of pairs of points.

One way to look for a separator is to start with a spacelike hyperplane
containing one string and missing the other. A small parallel translation
then separates the strings strictly. How much can this procedure miss?
For linearly independent directions with $e\cdot f>-1$, every spacelike
hyperplane containing either string meets the other exactly when the
strings are incomparable (Theorem~\ref{incidence-thm}). For $e\cdot f<-1$, the same
incidence property holds on a nonempty open family of separable pairs.
No separating normal for these pairs is orthogonal to either string
direction (Proposition~\ref{all-separators}).

Failure of separation in a prescribed order still leaves open the
possibility of separation in the reverse order. Comparable pairs for
which both attempts fail exist (Example~\ref{deg-counter}). Their directions must be
linearly independent and satisfy $e\cdot f=-1$ (Theorem~\ref{exceptional-direction}), and these
pairs form a nowhere dense subset of the space of disjoint pairs.

Finally, incomparability persists under small perturbations precisely
when $\Delta+C$ contains timelike vectors of both time orientations
(Proposition~\ref{interior-incomparability}). If an incomparable pair exhibits only null differences in one
orientation, an arbitrarily small translation of one string restores
comparability. The pairs with timelike differences of both orientations
form the common nonempty interior of the incomparable and inseparable
sets (Corollary~\ref{equal-int-nodense}).

The results obtained here provide a geometric and topological
description of the obstructions to causal ordering of pairs of
spacelike strings. Independently of their prospective applications
to perturbative sQFT, they reveal an interplay between causal
geometry, convex separation and the asymptotic behavior of
unbounded regions. They also suggest corresponding questions
for more general localization regions in Minkowski spacetime
and, eventually, in curved spacetimes.

\begin{figure}[!htbp]
\centering
\includegraphics[width=\linewidth]{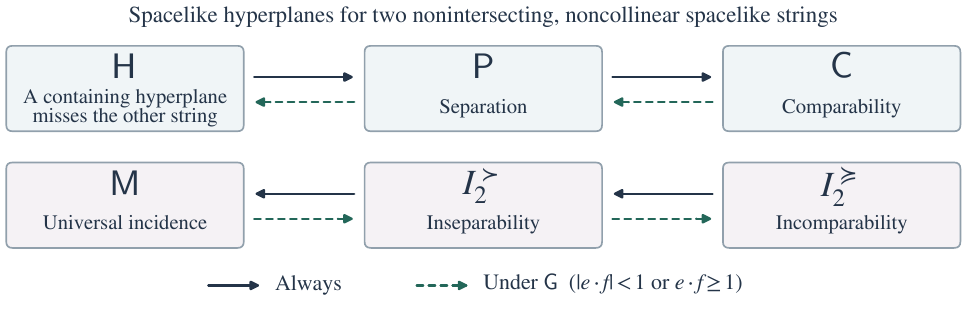}
\caption{Relations between the properties $\mathsf{C}$, $I_2^\later$, $I_2^\succ$, $\mathsf{H}$, $\mathsf{P}$ and $\mathsf{M}$ defined above, for nonintersecting and noncollinear spacelike strings. Solid arrows hold without an additional restriction on $W=\spn\{e,f\}$. Dashed arrows hold under $\mathsf{G}$: $W$ is a spacelike two-plane, or $e\cdot f\geq1$.  Within the space of nonintersecting, noncollinear pairs,
$I_2^{\later}$, $I_2^{\succ}$, and $\mathsf{M}$ are the
complements of $\mathsf{C}$, $\mathsf{P}$, and $\mathsf{H}$,
respectively. Hypothesis $\mathsf{G}$ is sufficient for the dashed implications and is not asserted to be necessary for each individual pair.}
\label{fig:causal-hyperplane-relations}
\end{figure}

Many of the geometric constructions underlying our results
are illustrated throughout the text. In particular, the main
results of this work are summarized in the diagrams presented
in Figures~\ref{fig:causal-hyperplane-relations}
and~\ref{fig:string-configuration-sets}.

The paper is organized as follows. Section \ref{sec2} establishes the geometric preliminaries and introduces the notions of comparability and separability. Section \ref{sec3} contains the main results of this work. In Section \ref{sec3.1}, we address the problem of separation in a prescribed time orientation. Section \ref{sec3.2} examines the relationship between comparability, separability, and hyperplane incidence through a classification based on the causal character of the plane spanned by the string directions. In Section \ref{sec3.3}, we investigate the topological properties of the sets of incomparable and inseparable configurations. Finally, Section \ref{sec4} discusses the implications of our results for string-localized quantum field theory and outlines possible extensions to more general localization regions and curved spacetimes.

\section{Geometric preliminaries}\label{sec2}

In this section we shall introduce some basic concepts and conventions that will be used throughout the entire text. Our conventions follow standard treatments of Lorentzian and semi-Riemannian geometry; see, e.g., \cite{Naber2012, ONeill1983, CoutoLymberopoulos2018}.

\begin{df}
\textbf{Minkowski space} is the vector space $\mathbb{R}^{1,3}$
equipped with the Lorentzian metric $g:\mathbb{R}^{1,3}\times\mathbb{R}^{1,3}\to\mathbb{R}$, defined by $g(u,v)=u^0v^0-u^1v^1-u^2v^2-u^3v^3=:u\cdot v$. The pair $(\mathbb{R}^{1,3},g)$ is said to have signature $(1,3)$. Moreover, \textbf{Minkowski spacetime} $\mathcal{M}$ is a
$4$-dimensional affine space modeled on $\mathbb{R}^{1,3}$ and
its elements are called \textbf{events}.
\end{df}

\begin{df}
    Let $q:\mathbb{R}^{1,3}\rightarrow\mathbb{R}$ be the quadratic form associated to $g$, given by $q(v)=g(v,v)=v^2$. A nonzero vector $v$\footnote{The zero vector is considered to have no causal character.} is said to be \textbf{timelike}, \textbf{spacelike}, or \textbf{lightlike} (or \textbf{null}) if $q(v)>0$, $q(v)<0$, or $q(v)=0$, respectively. Moreover, a timelike or lightlike vector $v$ is said to be \textbf{future-directed} or \textbf{past-directed} if $v^0>0$ or $v^0<0$, respectively. We shall use the abbreviations FDT, FDN, and FDC for future-directed timelike, null, and causal, respectively and similarly for past-directed.
\end{df}

\begin{df}
    Let $y\in\mathcal{M}$, then we define the \textbf{light} (or \textbf{null}) \textbf{cone}, \textbf{time cone} and \textbf{causal cone} as $\mathcal{N}(y):= \{x\in\mathcal{M}: q(x-y)=0\}$, $\mathcal{T}(y):= \{x\in\mathcal{M}: q(x-y)>0\}$ and $\mathcal{C}(y):= \{x\in\mathcal{M}: q(x-y)\geq 0\}$. The future and past null, time, and causal cones of
$y$ are given, respectively, by
\begin{equation*}
\begin{aligned}
    \mathcal{N}^\pm(y)
    &:=\{x\in\mathcal{M}:q(x-y)=0,\ \pm(x^0-y^0)\geq0\},\\
    \mathcal{T}^\pm(y)
    &:=\{x\in\mathcal{M}:q(x-y)>0,\ \pm(x^0-y^0)>0\},\\
    \mathcal{C}^\pm(y)
    &:=\mathcal{T}^\pm(y)\cup\mathcal{N}^\pm(y).
\end{aligned}
\end{equation*}
Thus each oriented null or causal cone contains its vertex $y$,
and each oriented time cone excludes it. For cones in the vector space based at the origin we also write $\mathcal{T}(0)$, $\mathcal{C}(0)$, and $\mathcal{N}(0)$ or simply $\mathcal{T}$, $\mathcal{C}$ and $\mathcal{N}$, and similarly for the oriented cones.
\end{df}

The causal prescription discussed in the introduction
motivates a geometric ordering relation which does not
require two events to be causally related. In particular,
spacelike separated events should admit either ordering,
whereas causally related events admit only the ordering
compatible with their causal relation. This motivates
the following definition, which also extends naturally
to localization regions. 

\begin{df}[Geometric time-ordering]\label{gordering} For distinct $x,y\in\mathcal{M}$ we say $x$ is \textbf{later than} $y$, in symbols $x\later y$, if $x$ is not contained in the past causal cone of $y$:
\begin{equation*}
   x\later y \iff x\notin \mathcal{C}^-(y).
\end{equation*}
For nonempty and nonintersecting subsets $R_1,R_2\subset\mathcal{M}$, we say that $R_1$ is later than $R_2$, symbolically $R_1\later R_2$, if all points in $R_1$ are later than all points in $R_2$. If either $R_1\later R_2$ or $R_2\later R_1$, we say $R_1$ and $R_2$ are \textbf{comparable}, otherwise, we say $R_1$ and $R_2$ are \textbf{incomparable}.   
\end{df}

    It is convenient to note that given nonempty and disjoint $R_1,R_2\subset\mathcal{M}$ the following holds:
    \begin{enumerate}[label=(\roman*)]
        \item $R_1\later R_2$ if and only if $R_1\cap \mathcal{C}^-(R_2)=\varnothing$\footnote{We use the notations $\mathcal{C}^\pm(R):=\bigcup\limits_{y\in R} \mathcal{C}^\pm(y)$, $\mathcal{T}^\pm(R):=\bigcup\limits_{y\in R} \mathcal{T}^\pm(y)$, and $\mathcal{N}^\pm(R):=\bigcup\limits_{y\in R} \mathcal{N}^\pm(y)$.};
        \item $R_1\later R_2$ and $R_2\later R_1$ if and only if $R_1$ and $R_2$ are spacelike separated;
        \item\label{incomp1} $R_1$ and $R_2$ are incomparable if and only if both $R_1\cap \mathcal{C}^-(R_2) \neq\varnothing$ and $R_1\cap \mathcal{C}^+(R_2) \neq\varnothing$.
    \end{enumerate}

Suppose in addition that $R_1$ and $R_2$ are connected. Their
difference set $R_1-R_2$ is then connected and avoids the origin.
If it meets both oriented causal cones, it meets both oriented
null cones. Indeed, for each orientation it either already meets
the null cone or contains a point inside the corresponding time
cone and a point outside its closure. In the latter case,
connectedness forces it to meet the boundary. By
item~\ref{incomp1}, incomparability of connected disjoint regions
is therefore equivalent to the existence of null differences of
both time orientations. We next ask when a single spacelike
hyperplane separates two regions.

\begin{df}
    A \textbf{hyperplane} (or \textbf{$3$-plane}) $\Sigma\subset \mathcal{M}$ is an affine codimension one subspace that is completely determined by its nonzero normal $u\in\mathbb{R}^{1,3}$ and any one of its points $y$ by
    \begin{equation*}
        \Sigma :=\{x\in\mathcal{M}: u\cdot (x-y)=0\}.
    \end{equation*}
    A hyperplane $\Sigma$ is said to be timelike if $u$ is spacelike, to be spacelike if $u$ is timelike, and to be null if $u$ is null. Throughout this work, the normal vectors of spacelike hyperplanes are taken to be future-directed timelike vectors. Accordingly, we regard spacelike hyperplanes as future-oriented. 
\end{df}

    The normal vector defining a hyperplane is unique only up to multiplication by a nonzero scalar. In particular, if $u$ is a future-directed timelike normal vector to a spacelike hyperplane $\Sigma$, then so is $\alpha u$ for every $\alpha>0$. Thus, the convention adopted above fixes the time orientation of the normal without requiring it to be normalized. Whenever convenient, we may choose the normal to be a unit timelike vector, $u^2=1$.

\begin{df}
Let $\Sigma\subset\mathcal{M}$ be a spacelike hyperplane. We say that $\Sigma$ \textbf{separates} two distinct points $x,y\in\mathcal{M}$, with $x$ above $\Sigma$ and $y$ below $\Sigma$, if

\begin{equation*}
x\in\mathcal{T}^+(\Sigma),
\qquad
y\in\mathcal{T}^-(\Sigma).
\end{equation*}

In this case, we write $x>\Sigma>y$, or $x\succ y$. More generally, for nonempty and disjoint subsets $R_1,R_2\subset\mathcal{M}$, we say that $R_1$ lies \textbf{above} $R_2$, denoted by $R_1\succ R_2$, if there exists a spacelike hyperplane $\Sigma$ such that
\begin{equation*}
    R_1>\Sigma>R_2,
\end{equation*}
meaning that every point of $R_1$ lies above $\Sigma$ and every point of $R_2$ lies below $\Sigma$.  We call $R_1$ and $R_2$ \textbf{separable by a spacelike hyperplane}, or simply \textbf{separable}, if $R_1\succ R_2$ or $R_2\succ R_1$. We call them \textbf{inseparable} if neither relation holds. 
\end{df}

Since the normal vector $u$ of a spacelike hyperplane $\Sigma$ is taken to be future-directed timelike, the condition $x\in\mathcal{T}^+(\Sigma)$ is equivalent to $u\cdot(x-z)>0$ for any $z\in\Sigma$. Similarly, $x\in\mathcal{T}^-(\Sigma)$ is equivalent to $u\cdot(x-z)<0$ for any $z\in\Sigma$. Thus, the notions of above and below are unambiguously determined by the chosen time orientation of the normal.

The notions of comparability and separability are equivalent for points. Although this fact is intuitive and straightforward, its proof may be pedagogically convenient.

\begin{prop}
    For every pair of distinct points $x,y\in\mathcal{M}$, $x\later y$ if and only if $x\succ y$.
\end{prop}

\begin{proof}

    Assume first that $\Sigma$ is a certain spacelike hyperplane for which $x>\Sigma >y$. Let $u$ be a future-directed timelike vector normal to $\Sigma$, and let $\xi\in\Sigma$. Then $u\cdot (x-\xi)>0$ and $u\cdot (y-\xi)<0$ and consequently, $u\cdot (x-y)>0$. Thus, since the inner product of an FDT vector with a PDC vector is negative, $x-y$ cannot be past-directed causal, and therefore $x\not\in\mathcal{C}^-(y)$, that is $x\later y$.

    Assume now that $x\later y$, then by Definition \ref{gordering},  $ x\notin \mathcal{C}^-(y)$ and either $x-y$ is a  null or timelike future-directed vector, or spacelike vector. In either case there exists a timelike future-directed vector $u$ such that $u\cdot(x-y)>0$. Pick a spacelike hyperplane $\Sigma'$ with normal vector $u$ that contains $y$ and translate it by $\epsilon u$ to obtain the hyperplane $\Sigma=\Sigma'+\epsilon u=\{q\in\mathcal{M}: u\cdot(q-(y+\epsilon u))=0\}$, then $u\cdot (x-(y+\epsilon u))=u\cdot(x-y)-\epsilon u^2$ and choosing $0<\epsilon<\frac{u\cdot (x-y)}{u^2}$, which has a positive upper bound since $u^2>0$, implies both $u\cdot (x-(y+\epsilon u))>0$ and $u\cdot (y-(y+\epsilon u))=-\epsilon u^2<0$, hence $x>\Sigma >y$.
    
\end{proof}

Let $R_1,R_2\subset\mathcal{M}$ be nonempty and disjoint.
Then $R_1\later R_2$ if and only if, for every
$x_1\in R_1$ and $x_2\in R_2$, there exists a spacelike
hyperplane $\Sigma_{x_1,x_2}$ such that
$x_1>\Sigma_{x_1,x_2}>x_2$. However, the separating
hyperplane may depend on the chosen pair of points,
and the existence of a single spacelike hyperplane
separating the two regions is not guaranteed.

The distinction between pointwise and global separation
is particularly relevant for unbounded localization
regions, since a global separator must accommodate
not only the relative positions of the regions but also
their directions of extension to infinity. In the
following section, we investigate this distinction for
spacelike strings and examine its relationship with
the incidence properties of spacelike hyperplanes
containing either string.

\begin{comment}
     Let $R_1,R_2\subset\mathcal{M}$ be nonempty and disjoint. Then $R_1\later R_2$  if and only if, for every $x_1\in R_1$ and $x_2\in R_2$, there exists a spacelike hyperplane $\Sigma_{x_1,x_2}$ such that $x_1>\Sigma_{x_1,x_2}>x_2$. In general, the separating hyperplane may depend on the chosen pair of points; the existence of a single spacelike hyperplane separating $R_1$ and $R_2$ is not required. Thus, geometric time-ordering of two sets is equivalent to their pointwise separability by spacelike hyperplanes, but does not necessarily imply their separation by a single such hyperplane. This distinction motivates the investigation in Section 3, where we examine the relationship  among geometric time-ordering of spacelike strings, spacelike-hyperplane separation of strings, and the existence of spacelike hyperplanes containing one string and disjoint from the other. 
\end{comment}
   
\section{Spacelike Strings and Causal Comparability}\label{sec3}

Throughout this section, we shall consider pairs of nonintersecting
spacelike strings. The geometry of such a pair is determined by the
relative position of its endpoints and by its two spacelike directions.
We begin by examining how these data constrain the existence of a
spacelike hyperplane separating the strings in a prescribed time
orientation. We then investigate the relationship between causal
comparability and the existence of spacelike hyperplanes containing
one string and disjoint from the other, paying particular attention
to the causal character of the plane spanned by the string directions.
Finally, we investigate the stability of incomparability and
inseparability under small perturbations of the endpoints and
directions.

\begin{figure}[!htbp]
\centering
\includegraphics[width=\linewidth]{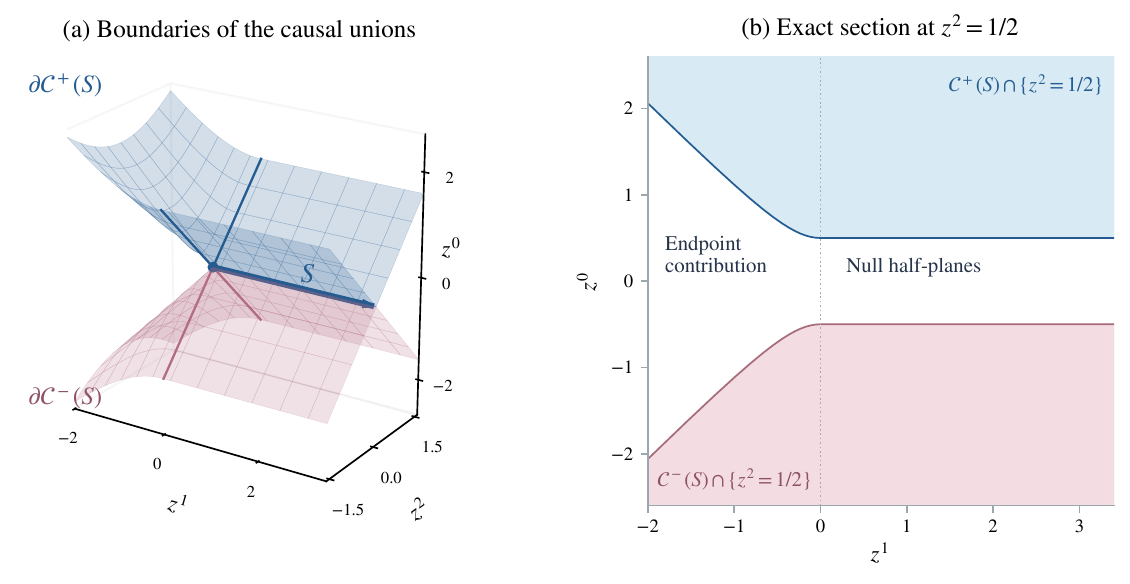}
\caption{(a) The causal future and past of a spacelike string. Take $x=(0,0,0,0)$, $e=(0,1,0,0)$ and $S=x+[0,\infty)e$. In the slice $z^3=0$, the blue and rose surfaces represent the boundaries of $\mathcal{C}^+(S)$ and $\mathcal{C}^-(S)$, respectively. They are given by $z^0=\pm\sqrt{(z^2)^2+\min\{z^1,0\}^2}$: for $z^1<0$ they coincide with the corresponding parts of the light cone of the endpoint, whereas for $z^1\geq0$ they consist of null half-planes meeting along $S$. The future region lies above the upper surface and the past region below the lower surface.  Figure (b) shows their sections at $z^2=1/2$. The plotted regions
are $\mathcal{C}^\pm(S)$, and their intersection
is precisely $S$. }

\label{fig:00_string_causal_cones}
\end{figure}

We begin with a geometric illustration of the causal cones of a
spacelike string in Figure~\ref{fig:00_string_causal_cones}.
Throughout this work, figures are used to complement the mathematical
arguments and provide geometric insight into the constructions
underlying our results.

\suppressfloats[t]

\subsection{Separation in a prescribed time orientation}\label{sec3.1}
Let $S=x+[0,\infty)e$ and $S'=y+[0,\infty)f$ be two nonintersecting spacelike strings. Set $\Delta:=y-x$, $W:=\spn\{e,f\}$ and $C:=\{sf-te:s,t\geq0\}$. The set of all differences between a point of $S'$ and a point of $S$ is precisely $\Delta+C$. The cone $C$ is closed: for independent directions it is the image of the closed quadrant under a linear isomorphism onto $W$, and for dependent directions it is a string or a line. Since $0\notin\Delta+C$, the condition $S'\later S$ is equivalent to $(\Delta+C)\cap \mathcal{C}^-=\varnothing$.

For a given $u\in\mathcal{T}^+$, the function $(s,t)\mapsto u\cdot(\Delta+sf-te)$ is strictly positive on the whole quadrant if and only if
\begin{equation}\label{normal-test}
 u\cdot\Delta>0,\qquad u\cdot f\geq0,\qquad u\cdot e\leq0.
\end{equation}
Indeed, the first inequality follows at $s=t=0$ and the other two follow by letting one parameter tend to infinity. Conversely, these inequalities give the positive lower bound $u\cdot\Delta$. The hyperplane through the midpoint of $x$ and $y$ with normal $u$ then separates the strings in the prescribed orientation $S'\succ S$.

The condition $S'\later S$ excludes past-directed causal vectors
from the set $\Delta+C$ of differences between points of the two
strings. A separating normal must also be nonnegative on the
direction cone $C$, since both strings extend to infinity.
The following theorem shows that a nonzero past-directed causal
vector in $C$ is the only obstruction to separation in this order. 
\newpage
\begin{thm}\label{oriented-separation}
Let $S,S'$ be two nonintersecting spacelike strings. Then
\begin{equation}\label{oriented-criterion}
 S'\succ S \quad\Longleftrightarrow\quad
 S'\later S \quad\text{and}\quad C\cap \mathcal{C}^-=\{0\}.
\end{equation}
\end{thm}
\begin{proof}
Suppose \(S'\succ S\) and choose a future-directed timelike normal
\(u\) satisfying \eqref{normal-test}. Then \(u\cdot c\geq0\) for
every \(c\in C\), and \(u\cdot(\Delta+c)\geq u\cdot\Delta>0\).
In the rest frame of this \(u\), every nonzero past-directed causal
vector \(v\) satisfies \(u\cdot v=\sqrt{u^2}\,v^0<0\).
It follows that \((\Delta+C)\cap\mathcal C^-=\varnothing\)
and \(C\cap\mathcal C^-=\{0\}\). This proves the forward implication.

Conversely, assume \(S'\later S\) and \(C\cap\mathcal C^-=\{0\}\).
By \eqref{normal-test} we seek a future-directed timelike \(u\) that
is nonnegative on \(C\) and satisfies \(u\cdot\Delta>0\). In a fixed inertial frame, let
\begin{equation*}
B := \{v\in\mathcal C^-:v^0=-1\}
   = \{(-1,\mathbf v):|\mathbf v|\leq 1\},
\end{equation*}
where $|\cdot|$ denotes the Euclidean norm on
$\mathbb R^3$. Thus $B$ is a closed Euclidean
unit ball in the affine hyperplane $v^0=-1$
and, in particular, is compact and convex.
Every nonzero past-directed causal vector is
a positive multiple of a unique point of $B$. We put \(B\) and \(-\Delta\) together because
negativity on \(B\) will force the normal to be future-directed
timelike, and negativity at \(-\Delta\) gives the strict endpoint gap.
To this end, set
\begin{equation*}
  K=\{(1-\lambda)v-\lambda\Delta:v\in B,\ 0\leq\lambda\leq1\}.
\end{equation*}
Since \(B\) is a compact convex ball, \(K\) is the convex hull of
\(B\cup\{-\Delta\}\) and is compact as the continuous image of
\(B\times[0,1]\).

We claim that \(K\cap C=\varnothing\). If
\(c=(1-\lambda)v-\lambda\Delta\in C\) with \(\lambda=0\), then
\(c=v\) is a nonzero element of \(C\cap\mathcal C^-\).
If \(0<\lambda\leq1\), then \(c/\lambda\in C\) and
\begin{equation*}
   \Delta+\frac{c}{\lambda}
       =\frac{1-\lambda}{\lambda}v\in\mathcal C^- .
\end{equation*}
This contradicts \(S'\later S\), since the left-hand side is a
difference between points of the two strings. At \(\lambda=1\)
this difference would be zero, giving an intersection.

By strong separation of the compact convex set \(K\) and the
closed convex cone \(C\) \cite[Corollary~11.4.2]{Rockafellar1970},
there is a linear functional \(\ell\) such that
\(\sup_{v\in K}\ell(v)<\inf_{c\in C}\ell(c)\).
A negative value on \(C\) would make \(\ell\) unbounded below
there by positive scaling. Hence \(\ell\geq0\) on \(C\), and the
infimum equals \(\ell(0)=0\). In particular \(\ell<0\) on \(K\).

By nondegeneracy of the Minkowski metric, write
\(\ell(v)=u\cdot v\) for every \(v\in\mathbb R^{1,3}\). Since
\(-\Delta\in K\), we have \(u\cdot\Delta>0\). Moreover, writing
\(v=(-1,\boldsymbol v)\) on \(B\) gives
\begin{equation*}
  0>\max_{v\in B}u\cdot v
    =\max_{|\boldsymbol v|\leq1}
         (-u^0-\boldsymbol u\cdot_{\mathrm E}\boldsymbol v)
    =-u^0+|\boldsymbol u| .
\end{equation*}
Here the spatial product is Euclidean. For \(\boldsymbol u\ne0\)
the maximum is attained at \(\boldsymbol v=-\boldsymbol u/|\boldsymbol u|\).
Thus \(u\) is future-directed timelike. Its nonnegativity on \(C\)
gives \(u\cdot f\geq0\) and \(u\cdot e\leq0\).
The hyperplane through \(x+\Delta/2\) with
normal \(u\) therefore separates \(S'\) above \(S\) by
\eqref{normal-test}.
\end{proof}

\begin{figure}[!htbp]
  \centering
  \includegraphics[width=\linewidth]{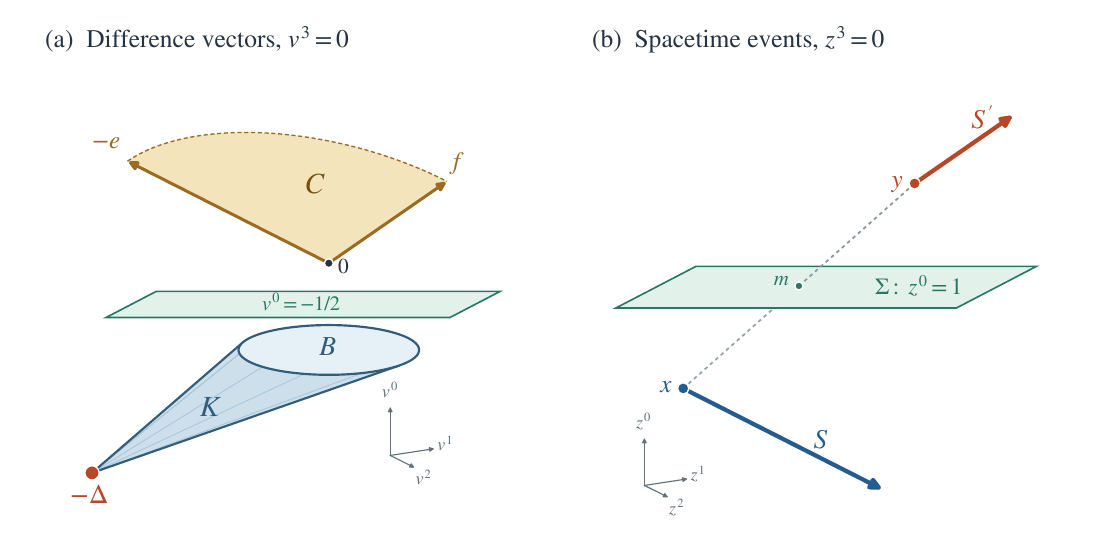}
  \caption{Two uses of the same future timelike normal \(u=(1,0,0,0)\).
  Take \(x=(0,0,0,0),\ y=(2,3,0,0),\ e=(-3/4,5/4,0,0)\) and
  \(f=(3/4,0,5/4,0)\).
  (a) The section \(v^3=0\) cuts \(B\) in a disk at \(v^0=-1\)
  and \(K\) in the solid with that base and apex \(-\Delta\).
  Since \(\sup_{v\in K}v^0=-1<0=\inf_{c\in C}c^0\), the level
  \(v^0=-1/2\) separates the two sets. The dashed arc crops \(C\)
  for display.
  (b) In spacetime the parallel level \(z^0=1\) passes through
  the midpoint \(m=x+\Delta/2\) and separates \(S'\) above \(S\).}
  \label{fig:oriented-separation-construction}
\end{figure}

Figure~\ref{fig:oriented-separation-construction} illustrates
how the solution of the auxiliary separation problem yields
a solution to the original one. Although the two separating
hyperplanes lie in different ambient spaces, they share
the same direction subspace $u^\perp$ and the same
future-directed timelike normal $u$. The separation of
$K$ and $C$ determines an admissible normal but does not
fix the affine position of the hyperplane separating
the strings. In particular, the hyperplane through
the midpoint of the string endpoints,
\begin{equation*}
\Sigma=\frac{x+y}{2}+u^\perp,
\end{equation*}
provides a separator in the prescribed time orientation.

A further consequence of Theorem~\ref{oriented-separation}
deserves some attention. Recall that if two points
$p,q\in\mathcal{M}$ are spacelike separated, then both
geometric time orderings are admissible, i.e.,
$p\later q$ and $q\later p$. Moreover, both orderings
can be realized by spacelike separating hyperplanes.
In other words, there exist spacelike hyperplanes
$\Sigma$ and $\Sigma'$ such that
\begin{equation*}
    p>\Sigma>q
    \qquad\text{and}\qquad
    q>\Sigma'>p.
\end{equation*}
It is therefore natural to ask whether the same holds
for two causally disjoint spacelike strings, that is,
two strings for which every point of one is spacelike
separated from every point of the other.

Observe that exchanging $S$ and $S'$ amounts to replacing
$\Delta$ and $C$ by $-\Delta$ and $-C$, respectively.
Consequently, from \eqref{oriented-criterion}, we obtain
\begin{equation*}
    S\succ S'
    \quad\Longleftrightarrow\quad
    S\later S'
    \quad\text{and}\quad
    C\cap\mathcal{C}^+=\{0\}.
\end{equation*}
Combining this equivalence with
\eqref{oriented-criterion}, we conclude that
\begin{equation}\label{both-orientations}
\begin{aligned}
    &S\succ S'\quad\text{and}\quad S'\succ S\\
    &\qquad\Longleftrightarrow\qquad
    S\later S',\quad S'\later S
    \quad\text{and}\quad
    C\cap\mathcal{C}=\{0\}.
\end{aligned}
\end{equation}

Thus, two causally disjoint spacelike strings admit
spacelike separating hyperplanes in both time orientations
if and only if every nonzero vector in $C$ is spacelike.
However, the fact that every vector in $\Delta+C$ is
spacelike does not imply that the same holds for every
nonzero vector in $C$.

The following example shows that even for causally
disjoint spacelike strings it may happen that only one
of the two admissible geometric time orderings can be
realized by a spacelike separating hyperplane. Moreover,
allowing null separating hyperplanes, as suggested in the
discussion following Lemma~2.2 of
\cite{CardosoMundVarilly2018}, does not, in general,
suffice to realize the other ordering by strict separation.

\begin{example}\label{asymmetric-separation}
There exist two causally disjoint spacelike strings
$S$ and $S'$ such that
\begin{equation*}
    S\later S',\qquad S'\later S,
    \qquad S\succ S',\qquad S'\not\succ S.
\end{equation*}
Moreover, there exists no null hyperplane $\Sigma$
such that $S'>\Sigma>S$.
\end{example}

\begin{proof}
Take $x=(0,0,0,0)$, $e=(0,1,0,0)$,
$f=(-1,1,1,0)$ and $\Delta=(0,0,0,1)$.
For every $s,t\geq 0$, we have $(\Delta+sf-te)^2=-(s-t)^2-1<0$. Consequently, $S$ and $S'$ are causally disjoint and,
in particular, $S\later S'$ and $S'\later S$.

Let us now investigate the causal character of the
vectors in $C$. We have
\begin{equation*}
    C=\{(-s,s-t,s,0):s,t\geq 0\}.
\end{equation*}
Setting $v(s,t):=sf-te=(-s,s-t,s,0)$, we obtain $v(s,t)^2=-(s-t)^2\leq 0$. Thus, $v(s,t)$ is causal if and only if $s=t$. Moreover, for every $s>0$, $v(s,s)=(-s,0,s,0)$ is a past-directed null vector. Hence
\begin{equation*}
    C\cap\mathcal{C}^-
    =\{\lambda(f-e):\lambda\geq 0\}
    \qquad\text{and}\qquad
    C\cap\mathcal{C}^+=\{0\}.
\end{equation*}
It follows from Theorem~\ref{oriented-separation},
applied to both time orientations, that $ S\succ S'$ and $S'\not\succ S.$

For completeness, a spacelike hyperplane realizing
the former ordering can be explicitly constructed.
Indeed, taking the FDT vector $u=(1,0,0,1/2)$,
we obtain $ u\cdot(x+te)=0$ and $u\cdot(y+sf)=-\frac{1}{2}-s$ for every $s,t\geq 0$. Thus, the spacelike hyperplane $\Sigma'=\left\{z\in\mathcal{M}: \ u\cdot z=-1/4\right\}$ satisfies $S>\Sigma'>S'$.

It remains to show that there exists no null hyperplane
$\Pi$ such that $S'>\Pi>S$. Suppose, on the
contrary, that such a hyperplane exists and let $u$ be
a future-directed null normal to $\Pi$. Since both
strings are unbounded, we necessarily have
\begin{equation*}
    u\cdot f\geq 0,\qquad
    u\cdot e\leq 0,\qquad
    u\cdot\Delta>0.
\end{equation*}
The first two inequalities imply that
$u\cdot(f-e)\geq 0$. On the other hand, since $f-e$
is past-directed null and $u$ is future-directed null,
we must have $u\cdot(f-e)\leq 0$. Hence
$u\cdot(f-e)=0$, which implies that $u$ is proportional
to $e-f$. Consequently, $u\cdot\Delta=0$,
contradicting the third inequality.
\end{proof}

The preceding example illustrates the role played by
the asymptotic directions of the strings in the problem
of separation in a prescribed time orientation. To
better understand the geometric obstructions identified
in Theorem~\ref{oriented-separation}, we investigate in
the following subsection the geometry of $C$ in relation
to the causal character of the plane spanned by the
string directions.

\FloatBarrier

\FloatBarrier

\subsection{Incidence and the cone of difference directions}\label{sec3.2}

We now require the spacelike hyperplane to contain one of the
strings. Its normal must therefore be orthogonal to that string's
direction. We first show that, for incomparable strings, every
such hyperplane meets the other string.  

\begin{lemma}\label{incomp-nohyp}
Let $S$ and $S'$ be two nonintersecting spacelike strings. If $S$ and
$S'$ are incomparable, then every spacelike hyperplane containing $S$
intersects $S'$, and every spacelike hyperplane containing $S'$ intersects
$S$.
\end{lemma}

\begin{proof}
     Let $S=x+[0,\infty)e$ and $S'=y+[0,\infty)f$ be incomparable strings, then $\exists y_-,y_+\in S'$ such that $y_-\in\mathcal{N}^-(S)$ and $y_+\in\mathcal{N}^+(S)$. Let $y_-=y+s_-f$ and $y_+=y+s_+f$ with $s_-, s_+\in [0,\infty )$, then $\exists t_-,t_+\in [0,\infty)$ for which $v_-:=(y+s_-f)-(x+t_-e)$ and $v_+:=(y+s_+f)-(x+t_+e)$ are PDN and FDN vectors, respectively. Moreover, let $\Sigma$ be a spacelike hyperplane given by
     \begin{equation*}
         \Sigma=\{z\in\mathcal{M}: u\cdot(z-\xi)=0\},
     \end{equation*}
     where $u$ is an FDT vector and $\xi$ any fixed point in $\Sigma$. Assume $\Sigma$ contains $S$, then $u\cdot (x+te-\xi)=0 \ \forall t\geq 0$. Since for any FDT vector $w$ we must have $w\cdot v_-<0$ and $w\cdot v_+>0$, it follows in particular that

     \begin{equation*}
\begin{split}
u\cdot v_- & = u\cdot [(y+s_-f)-(x+t_-e)] \\
 & = u\cdot [(y+s_-f-\xi )-(x+t_-e-\xi )] \\
 & =  u\cdot (y+s_-f-\xi )-u\cdot (x+t_-e-\xi ) \\
 & = u\cdot (y+s_-f-\xi ) <0
\end{split}
\end{equation*}

and similarly

    \begin{equation*}
u\cdot v_+=u\cdot (y+s_+f-\xi ) >0
    \end{equation*}
Let $\varphi: [0,\infty)\rightarrow\mathbb{R}$ be the affine function given by $\varphi (s):=u\cdot (y+sf-\xi )=u\cdot (y-\xi)+(u\cdot f)s$. Since $\varphi (s_-)=u\cdot v_-<0$ and $\varphi (s_+)=u\cdot v_+>0$, by the Intermediate Value Theorem, $\exists s_0\in (\min\{s_-,s_+\},\max\{s_-,s_+\})$ such that $\varphi (s_0):=u\cdot (y+s_0f-\xi )=0$ and consequently $y+s_0f\in\Sigma$, that is $S'\cap\Sigma\neq\varnothing$. The proof that every spacelike hyperplane containing $S'$ intersects $S$ is completely analogous, just exchange the roles of $S$ and $S'$.

\end{proof}

\begin{figure}[!htbp]
\centering
\includegraphics[width=\linewidth]{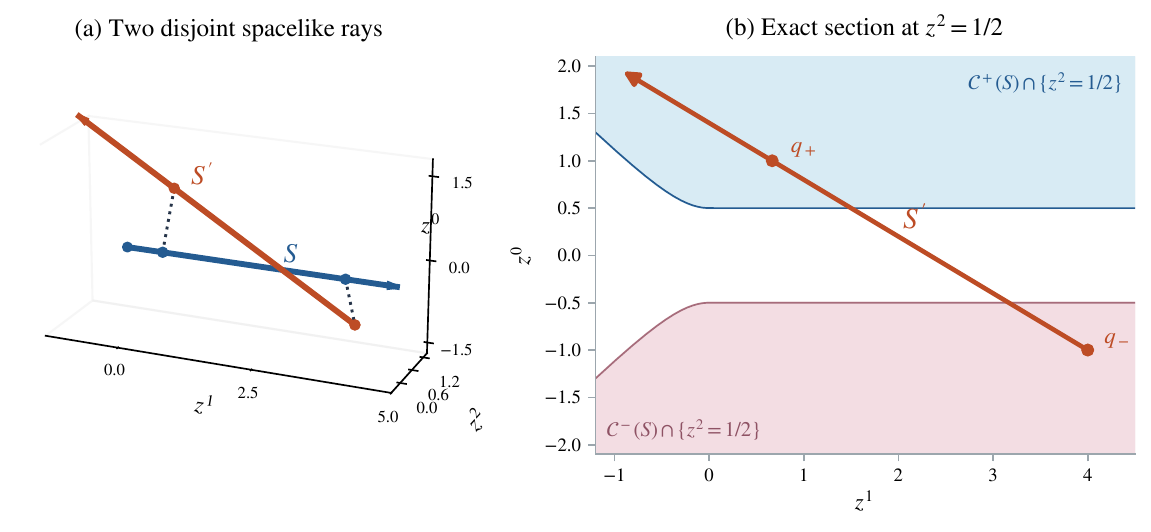}
\caption{Two nonintersecting, incomparable spacelike strings. Let $x=0$, $e=(0,1,0,0)$, $y=(-1,4,1/2,0)$ and $f=(3/4,-5/4,0,0)$, so that $S=x+[0,\infty)e$ and $S'=y+[0,\infty)f$. Panel (a) shows the strings in the slice $z^3=0$ and two timelike differences. Panel (b) it is shown the section $z^2=1/2$, $z^3=0$, of $\mathcal{C}^\pm(S)$. The points $q_-=y$ and $q_+=y+(8/3)f$ satisfy $q_--4e=(-1,0,1/2,0)$ and $q_+-(2/3)e=(1,0,1/2,0)$. Thus $q_-\in S'\cap\mathcal{C}^-(S)$ and $q_+\in S'\cap\mathcal{C}^+(S)$. The string $S$ is outside the section in panel (b). Arrowheads indicate continuation of the strings.}
\label{fig:01_incomparable}
\end{figure}

The two opposite time orientations in the preceding lemma are illustrated
in Figure~\ref{fig:01_incomparable}. In that example both differences
are timelike. This stronger property does not follow from incomparability
alone; the distinction will be examined in
Lemmas~\ref{timelike-increments} and~\ref{timelike-entry}.

Lemma \ref{incomp-nohyp} establishes a necessary incidence property
of incomparable strings. In order to determine whether
this property also characterizes incomparability, we
must first distinguish two geometrically different
situations that may arise when the string directions
are linearly dependent. Two such strings may lie on
distinct parallel lines, or they may be contained
in the same affine line. The latter configuration
requires particular attention, since every hyperplane
containing either string necessarily contains the
supporting line of both. This motivates the following
definition.

\begin{df}
   We define the \textbf{supporting line} of a string $S=x+[0,\infty)e$ to be the line $x+\mathbb{R}e$. Moreover, we say two strings are  \textbf{collinear} if their supporting lines coincide.
\end{df}

\begin{lemma}\label{lin-dep}
    Let  $S=x+[0,\infty)e$ and $S'=y+[0,\infty)f$ be nonintersecting spacelike strings. If $\{e,f\}$ is linearly dependent, then $S$ and $S'$ are comparable. Moreover, every spacelike hyperplane containing one of the strings contains the other if and only if the strings $S$ and $S'$ are collinear.
\end{lemma}

\begin{proof}
    Let $S=x+[0,\infty)e$ and $S'=y+[0,\infty)f$ be two nonintersecting spacelike strings and assume $\{e,f\}$ is linearly dependent, then, since $e^2=f^2=-1$, $f=\alpha e$ with $\alpha=\pm1$. Let $u\in e^\perp\cap\mathcal{T}^+$\footnote{By abuse of notation we denote the orthogonal complement subspace $\{e\}^\perp:=\{w\in\mathbb{R}^{1,3}: \ w\cdot e=0\}$ simply by $e^\perp$. This notation is used throughout the entire text.} and set $\Delta:=y-x$ and $d(s,t):=\Delta+sf-te=\Delta+(\alpha s-t)e$. Thus, $u\cdot d(s,t)=u\cdot\Delta$. Assume $u\cdot\Delta=0$ for every $u\in e^\perp\cap\mathcal{T}^+$. Since $e^\perp\simeq\mathbb{R}^{1,2}$, defining the linear functional $\mathcal{L}_\Delta: e^\perp\rightarrow\mathbb{R}$ given by $\mathcal{L}_\Delta(v):=v\cdot\Delta$ and noticing that $e^\perp\cap\mathcal{T}^+$ is an open subset of $e^\perp$, the vanishing of the linear functional $\mathcal{L}_\Delta$ on the open subset $e^\perp\cap\mathcal{T}^+$ implies that $\mathcal{L}_\Delta$ be identically zero on all of $e^\perp$, hence $\Delta\in (e^\perp)^\perp=\mathbb{R}e$, that is $\exists \lambda\neq0$ such that $\Delta=\lambda e$. Consequently $y+sf=x+(\lambda+\alpha s) e$ and the points of $S$ and $S'$ are all in the same supporting line,  which together with the hypothesis of non intersection imply $S$ and $S'$ are causally disjoint and therefore comparable. Assume now that $\exists  u_0\in e^\perp\cap\mathcal{T}^+$ such that $u_0\cdot d(s,t)$ has a definite sign. Consequently the hyperplane $\Sigma_S$ containing $S$ and characterized by $u_0$ satisfies the property $\Sigma_S\cap S'=\varnothing$ and comparability of $S$ and $S'$ follows from the contrapositive of Lemma \ref{incomp-nohyp}. 
    
    For the second assertion in the lemma, given two nonintersecting strings $S$ and $S'$, assume that every spacelike hyperplane containing one of the strings also contains the other, and we shall prove that the strings are collinear. Let $\Sigma_S=\{z\in\mathcal{M}: u\cdot(z-\xi)=0\}$ be a spacelike hyperplane containing $S$, then $u\cdot (x-\xi)=0$ and $u\cdot e=0$. Assume $S'\subset\Sigma_S$, then we must also have
    \begin{equation}\label{udeltauf}
            u\cdot\Delta=u\cdot (y-x)=0,\qquad u\cdot f=0       
    \end{equation}
    
    Again consider the linear functionals $\mathcal{L}_\Delta$ and $\mathcal{L}_f: e^\perp\rightarrow\mathbb{R}$ given by $\mathcal{L}_f(v):=v\cdot f$. The openness of $e^\perp\cap\mathcal{T}^+$ in $e^\perp$ and the validity of equations (\ref{udeltauf}) for every future-directed timelike vector $u\in e^\perp\cap\mathcal{T}^+$ together imply the linear functionals $\mathcal{L}_\Delta$ and $\mathcal{L}_f$ must be both identically zero on all of $e^\perp$, which implies $\Delta, f\in (e^\perp)^\perp=\mathbb{R}e$, that is $\exists \lambda\neq0$ such that $\Delta=\lambda e$ and $f=\alpha e$ for $\alpha=\pm1$ and consequently $y+sf=x+(\lambda+\alpha s) e$ and the points of $S$ and $S'$ are all in the same supporting line. Since the converse is straightforward, we are done.
\end{proof}

The preceding classification describes the possible
causal characters of the asymptotic difference
directions. We next examine more closely the causal
character of the actual differences between points
of two incomparable strings.

Although incomparability only requires causal
differences of both time orientations, the
distinction between null and timelike differences
becomes essential when one considers perturbations
of the strings. Timelike differences persist under
sufficiently small perturbations of their defining
parameters, whereas null differences need not.
Consequently, understanding when a null contact
can be replaced by a timelike one will be important
for the topological investigation carried out in
Section \ref{sec3.3}. We begin by deriving some
geometric consequences of the existence of null
differences of both time orientations.

For linearly independent $e,f$, the causal character of
$W=\spn\{e,f\}$ is determined by the Gram matrix of the restricted
Minkowski metric \cite{CoutoLymberopoulos2018}. Since $e^2=f^2=-1$,
this matrix is 

\begin{equation*}
    G(e,f)=
\begin{pmatrix}
-1 & e\cdot f\\
e\cdot f & -1
\end{pmatrix},
\end{equation*}

and therefore

\begin{equation}\label{Gram}
    \det G(e,f)=1-(e\cdot f)^2.
\end{equation}

\begin{figure}[!htbp]
\centering
\includegraphics[width=\linewidth]{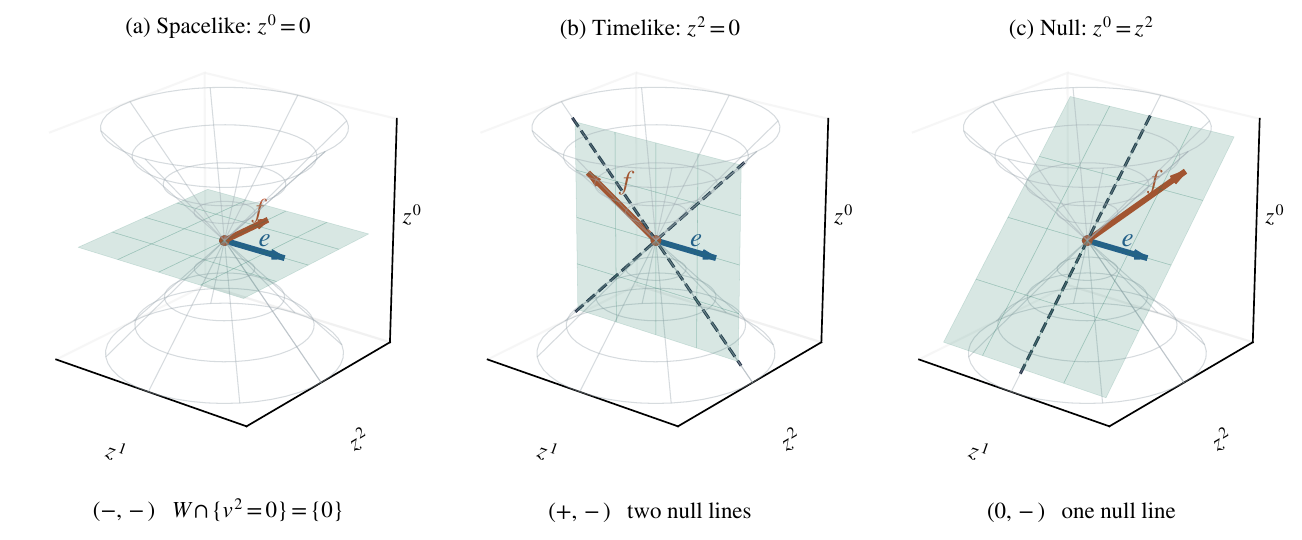}
\caption{The three possible causal characters of $W=\spn\{e,f\}$, shown in the slice $z^3=0$. The wireframes represent $\mathcal{N}(0)$. (a) $W=\{z^0=z^3=0\}$ is spacelike and has no null vector. (b) $W=\{z^2=z^3=0\}$ is Lorentzian and contains two null lines. (c) $W=\{z^0=z^2,\ z^3=0\}$ is degenerate and contains exactly one null line, namely $W\cap W^\perp$. The arrows use $e=(0,1,0,0)$ and, respectively, $f=(0,0,1,0)$, $f=(3/4,-5/4,0,0)$ and $f=(1,1,1,0)$. Dashed lines mark the null directions in $W$. With the metric convention of the manuscript, the displayed signatures are $(-,-)$, $(+,-)$ and $(0,-)$.}
\label{fig:03_direction_planes}
\end{figure}

Consequently, for the linearly independent vectors $e$ and $f$, the subspace $W$ is spacelike, null, or timelike according as $|e\cdot f|<1$, $|e\cdot f|=1$, $|e\cdot f|>1$,
%\begin{equation*}
%    |e\cdot f|<1,\qquad |e\cdot f|=1,\qquad |e\cdot f|>1,
%\end{equation*}
respectively. Moreover, a null plane is also called degenerate and a timelike plane has Lorentzian signature. On a spacelike plane the negative of the restricted Minkowski metric is Riemannian. For dependent directions $f=\pm e$, the span is a spacelike line. The intersections of the direction plane with the null cone in these three cases are shown in Figure~\ref{fig:03_direction_planes}.

\newpage

\begin{lemma}\label{cones}
    Let $e$ and $f$ be two linearly independent, unit, spacelike
    vectors in $\mathbb{R}^{1,3}$ and let $W:=\spn\{e,f\}$ and
    $C:=\{sf-te:s,t\in[0,\infty)\}$. Then
    \begin{enumerate}
        \item If $W$ is spacelike, then $C$ is spacelike\footnote{We call a cone spacelike if each of its nonzero
vectors is spacelike.}.

        \item If $W$ is timelike and $e\cdot f>1$,
        then $C$ is spacelike. If $W$ is timelike and $e\cdot f<-1$,
        then $C$ contains exactly one of the two causal cones
        $W\cap\mathcal{C}^+$ and $W\cap\mathcal{C}^-$.

        \item If $W$ is null and $e\cdot f=1$,
        then $C$ is spacelike. If $W$ is null and $e\cdot f=-1$,
        then the null vectors in $C$ form the string
        $\{\lambda(f-e):\lambda>0\}$.
    \end{enumerate}
\end{lemma}

\begin{proof}
    In order to investigate the causal type of the subspace $W$ we may simply verify its null vectors. $W$ is timelike if it contains two linearly independent null vectors, it is spacelike if it contains no null vectors, and it is null if it contains only one null supporting line.
    Let $v(s,t):=sf-te\in W$, with $s,t\in\mathbb{R}$, be a nonzero vector. Then, $v^2(s,t)=-s^2-2(f\cdot e)ts-t^2$ and since for $t=0$, $v(s,0)$ is spacelike for every $s\neq0$, to investigate the null vector structure of $W$ we may assume $t\neq 0$. Since every null line has a representative with $t>0$, we fix such a $t$ and write $t_+=t_-=t$ below. Thus,
    \begin{equation}\label{vsquared}
        v^2(s,t)=0\iff s_\pm=\left[-f\cdot e \pm\sqrt{(f\cdot e)^2-1}\right]t_{\pm}.
    \end{equation}

    The analysis can be broken into three distinct exhaustive cases, which are also illustrated in Figure~\ref{fig:05_difference_cones}. 
\begin{enumerate}[label=\roman*)]
    \item $\bm{(f\cdot e)^2<1}$. From equation (\ref{vsquared}), we notice that, in this case,  in accordance with the previous Gram matrix analysis immediately after equation (\ref{Gram}),  there is no real solution and consequently no nonzero vector is null, and in particular the cone $C\subset W$ is spacelike.
    \item $\bm{f\cdot e =\pm 1}$. In this case, there is only one solution to (\ref{vsquared}) and $N:=\spn\{(f\cdot e)f+e\}$ is the null supporting line in $W$. Moreover, if $f\cdot e=1$, then $N\cap C=\{0\}$ and $C$ is therefore spacelike. However, in case $f\cdot e=-1$, then since $-f+e\in-C$, the null vectors in $C$ are of the form $\alpha(f-e)$ with $\alpha>0$,  which are all of the same time orientation, that is either all future-directed or all past-directed.
    \item $\bm{(f\cdot e)^2>1}$. In this case, there exist two distinct real solutions to (\ref{vsquared}). Moreover, since $v(s_+,t_+)\cdot v(s_-,t_-)=2t_+t_-[(f\cdot e)^2-1]\neq0$, it follows that $v(s_+,t_+)$ and $v(s_-,t_-)$ are linearly independent null vectors. If $f\cdot e>1$ then $s_+,s_-<0$ and $v^2(s,t)>0$ for $s\in(s_-,s_+)\subset(-\infty,0)$ and $v^2(s,t)<0$ for $s\in\mathbb{R}\setminus[s_-,s_+]$ and  $C\cap\mathcal{C}=\{0\}$ hence $C$
     is spacelike. In case $f\cdot e <-1$, choosing the representatives with $t_+=t_-=t>0$, $v(s_+,t_+)\cdot v(s_-,t_-)=2t_+t_-[(f\cdot e)^2-1]>0$ and $v(s_+,t_+)$ and $v(s_-,t_-)$  are linearly independent null vectors in $C$ with the same time orientation, that is, in this case $C$ either contains the future causal cone or the past causal cone of $W$, but not both. 

\end{enumerate}    
    
\end{proof}

\par\medskip
\noindent
\begin{minipage}{\linewidth}

{\centering
\includegraphics[
    width=\linewidth,
    height=0.55\textheight,
    keepaspectratio
]{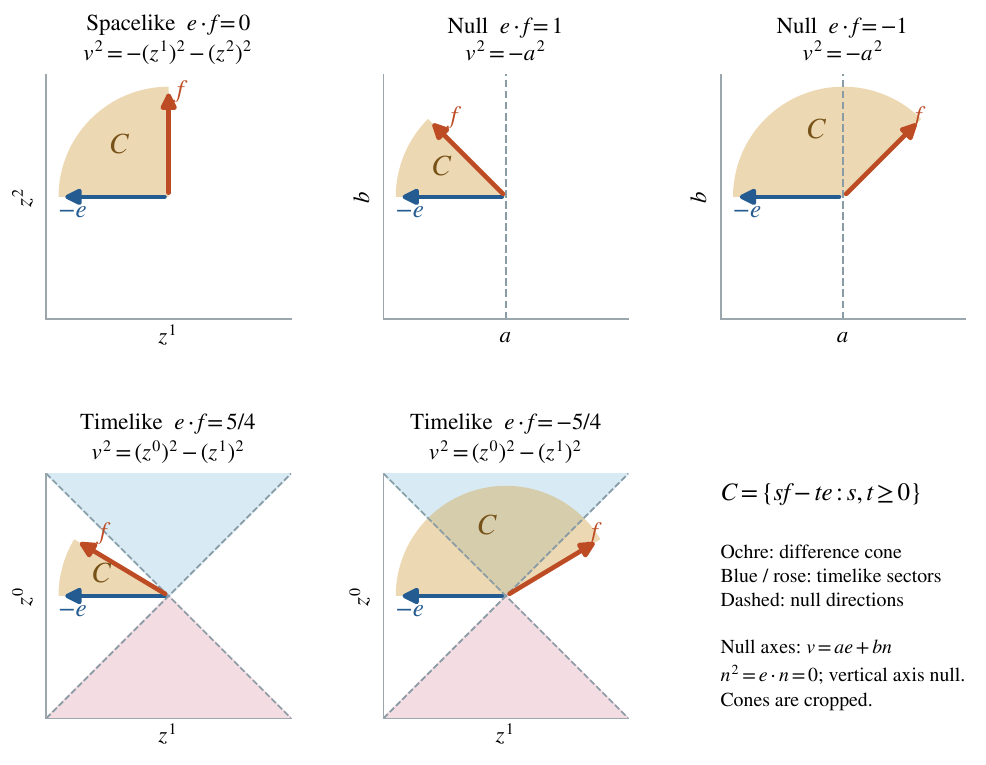}
\par}

\captionof{figure}{The position of
$C=\{sf-te:s,t\in[0,\infty)\}$ in $W=\spn\{e,f\}$
for representative values of $e\cdot f$. The ochre
sector is bounded by the directions $-e$ and $f$ and
is cropped for display. In the null-plane illustrations,
write $v=ae+bn$, where $n$ is null and orthogonal to $e$;
thus $v^2=-a^2$, and the vertical axis is null.
For $e\cdot f=1$, $C$ is spacelike; for $e\cdot f=-1$,
it contains one null string. In the timelike-plane
illustrations, $C$ is spacelike when $e\cdot f>1$,
whereas for $e\cdot f<-1$ it contains the future
causal cone of $W$ in the illustrated orientation.
Time reversal gives the past-directed alternative.
The blue and rose sectors are the future and past
timelike sectors in $W$.}
\label{fig:05_difference_cones}

\par\medskip

The preceding classification also allows us to
distinguish intersection with a causal cone from
intersection with its timelike part. Although
incomparability provides causal differences of both
time orientations, these differences need not be
timelike. We first examine what follows from
subtracting the two null differences used in
Lemma~\ref{incomp-nohyp}.

\end{minipage}
\par\medskip

\begin{lemma}\label{timelike-increments}
Let $S=x+[0,\infty)e$ and $S'=y+[0,\infty)f$ be nonintersecting and incomparable spacelike strings, with $e^2=f^2=-1$, and set
$\Delta:=y-x$, $W:=\spn\{e,f\}$ and
$C:=\{sf-te:s,t\in[0,\infty)\}$.
Choose $s_\pm,t_\pm\in[0,\infty)$ such that
\begin{equation*}
     v_-:=\Delta+s_-f-t_-e\in\mathcal{N}^-,
 \qquad v_+:=\Delta+s_+f-t_+e\in\mathcal{N}^+.
\end{equation*}
Then $v_+-v_-$ is future-directed timelike and $W$ is timelike.
Moreover, $(s_+-s_-)(t_+-t_-)(e\cdot f)<0.$ If $e\cdot f<-1$, the two parameter differences have the same sign and
\begin{equation*}
    S'\cap\mathcal{T}^+(S)\neq\varnothing
 \quad\text{or}\quad S'\cap\mathcal{T}^-(S)\neq\varnothing.
\end{equation*}
More precisely, the future time cone is intersected when $s_+>s_-$ and $t_+>t_-$, and the past time cone is intersected when $s_+<s_-$ and $t_+<t_-$. If $e\cdot f>1$, the two parameter differences have
opposite signs. More precisely, if $s_+>s_-$ and
$t_+<t_-$, then
\begin{equation*}
    t_+>0 \Longrightarrow S'\cap\mathcal{T}^+(S)\neq\varnothing,
\qquad
s_->0 \Longrightarrow S'\cap\mathcal{T}^-(S)\neq\varnothing.
\end{equation*}
If $s_+<s_-$ and $t_+>t_-$, then
\begin{equation*}
    s_+>0 \Longrightarrow S'\cap\mathcal{T}^+(S)\neq\varnothing,
\qquad
t_->0 \Longrightarrow S'\cap\mathcal{T}^-(S)\neq\varnothing.
\end{equation*}

\end{lemma}

\begin{proof}
The existence of $v_-$ and $v_+$ follows from item \ref{incomp1} after Definition \ref{gordering} and the connectedness argument that follows it. Since $v_+$ and $-v_-$
are FDN vectors, their sum $v_+-v_-$ is future-directed causal.
Assume this sum is null. Then $v_+$ and $-v_-$ are positive
multiples of the same null vector, hence both lie in the same light string. Consequently, there exists $\lambda\in(0,1)$ such that
\begin{equation*}
     0=\lambda v_++(1-\lambda)v_-
 =\Delta+[\lambda s_++(1-\lambda)s_-]f
         -[\lambda t_++(1-\lambda)t_-]e.
\end{equation*}
Both parameters are nonnegative, which implies $S\cap S'\neq\varnothing$, a contradiction. Therefore, $v_+-v_-$ is an FDT vector. Moreover, setting $a:=s_+-s_-$ and $b:=t_+-t_-$ we get
\begin{equation*}
    v_+-v_-=af-be\in W,\qquad
 0<(v_+-v_-)^2=-a^2-b^2-2ab(e\cdot f).
\end{equation*}

Hence $W$ contains a timelike vector and is therefore Lorentzian by equation \eqref{Gram}.
If $e\cdot f<-1$, then $ab>0$, whereas if $e\cdot f>1$, then $ab<0$.

Assume now $e\cdot f<-1$. In case $a,b>0$, increase the parameters
of $v_+$ by $a$ and $b$, obtaining
\begin{equation*}
    \Delta+(s_++a)f-(t_++b)e=v_++(af-be)=v_++(v_+-v_-).
\end{equation*}

This is the sum of an FDN vector and an FDT vector, and is therefore
FDT. Since $s_++a,t_++b\geq0$, $S'\cap\mathcal{T}^+(S)\neq\varnothing$.
In case $a,b<0$, increase the parameters of $v_-$ by $-a$ and $-b$:
\begin{equation*}
    \Delta+(s_--a)f-(t_--b)e=v_--(af-be)=v_-+(v_--v_+).
\end{equation*}
This is the sum of a PDN vector and a PDT vector, and is therefore
PDT. Hence $S'\cap\mathcal{T}^-(S)\neq\varnothing$.

Assume finally that $e\cdot f>1$, so $ab<0$.
If $a>0$ and $b<0$, consider
\begin{equation*}
v_++\varepsilon(v_+-v_-)
=\Delta+(s_++\varepsilon a)f-(t_++\varepsilon b)e.
\end{equation*}
This vector is future-directed timelike, and its
parameters remain nonnegative for sufficiently small
$\varepsilon>0$ whenever $t_+>0$. Similarly,
\begin{equation*}
v_-+\varepsilon(v_--v_+)
=\Delta+(s_--\varepsilon a)f-(t_--\varepsilon b)e
\end{equation*}
is past-directed timelike and has nonnegative parameters
for sufficiently small $\varepsilon>0$ whenever $s_->0$.
If $a<0$ and $b>0$, the same argument applies with
the roles of the two parameters exchanged.
\end{proof}

Thus, when $e\cdot f<-1$, incomparability necessarily
involves a timelike difference of at least one orientation.
When $e\cdot f>1$, endpoint restrictions can prevent both
of the preceding extensions. In particular, if neither
time cone is intersected, the future and past null
contacts must involve opposite string endpoints:
either $t_+=s_-=0$ or $s_+=t_-=0$. The preceding conditions are sufficient but not necessary:
an endpoint may prevent extension in the direction
$v_+-v_-$ without excluding timelike entry through
a different variation of the string parameters.
The following lemma gives necessary and sufficient
conditions for entry into each oriented time cone.

\begin{lemma}\label{timelike-entry}
Under the hypotheses of Lemma \ref{timelike-increments},
for either choice of sign,
\begin{equation*}
    S'\cap\mathcal{T}^\pm(S)\neq\varnothing
\end{equation*}
if and only if at least one of the following holds:
\begin{enumerate}
    \item $v_\pm\cdot f>0$;
    \item $v_\pm\cdot e<0$;
    \item $s_\pm>0$ and $v_\pm\cdot f<0$;
    \item $t_\pm>0$ and $v_\pm\cdot e>0$.
\end{enumerate}
\end{lemma}

\begin{proof}
If $v_\pm\cdot f>0$, increase $s_\pm$ by $\varepsilon>0$. The resulting difference satisfies
\begin{equation*}
    (v_\pm+\varepsilon f)^2
=2\varepsilon(v_\pm\cdot f)-\varepsilon^2>0
\end{equation*}
for sufficiently small $\varepsilon>0$.

If $v_\pm\cdot e<0$, increase $t_\pm$ by
$\varepsilon>0$. Then
\begin{equation*}
    (v_\pm-\varepsilon e)^2=-2\varepsilon(v_\pm\cdot e)-\varepsilon^2>0
\end{equation*}
for sufficiently small $\varepsilon>0$.

If $s_\pm>0$ and $v_\pm\cdot f<0$, decrease
$s_\pm$ by choosing $0<\varepsilon<
\min\{s_\pm,-2v_\pm\cdot f\}$. The parameter $s_\pm-\varepsilon$ remains nonnegative, and the resulting difference is
\begin{equation*}
    \Delta+(s_\pm-\varepsilon)f-t_\pm e
=v_\pm-\varepsilon f,
\end{equation*}
with
\begin{equation*}
    (v_\pm-\varepsilon f)^2
=-2\varepsilon(v_\pm\cdot f)-\varepsilon^2>0.
\end{equation*}

Finally, if $t_\pm>0$ and $v_\pm\cdot e>0$,
decrease $t_\pm$ by choosing $0<\varepsilon<
\min\{t_\pm,2v_\pm\cdot e\}$. The parameter $t_\pm-\varepsilon$ remains nonnegative, and the resulting difference is
\begin{equation*}
    \Delta+s_\pm f-(t_\pm-\varepsilon)e
=v_\pm+\varepsilon e,
\end{equation*}
with
\begin{equation*}
    (v_\pm+\varepsilon e)^2
=2\varepsilon(v_\pm\cdot e)-\varepsilon^2>0.
\end{equation*}

In each case, taking $\varepsilon$ sufficiently small
also preserves the time orientation, since the
resulting vector converges to the null
vector $v_\pm$.

Conversely, if none of the four conditions holds, then
\begin{equation*}
    v_\pm\cdot f\leq0,\qquad v_\pm\cdot e\geq0,\qquad
s_\pm(v_\pm\cdot f)=t_\pm(v_\pm\cdot e)=0.
\end{equation*}
Consequently, for every $s,t\geq0$,
\begin{equation*}
    v_\pm\cdot(\Delta+sf-te)
=s(v_\pm\cdot f)-t(v_\pm\cdot e)\leq0.
\end{equation*}
No such difference can therefore be timelike with
the same time orientation as $v_\pm$.
\end{proof}

The following is a somewhat counterintuitive example of incomparability of strings happening with only null contacts.
\begin{example}\label{null-only-incomparability} The conclusion that at least one time cone is intersected does not
hold for all incomparable strings. Indeed, choose
\begin{equation*}
 x=(0,0,0,0),\qquad e=(0,1,0,0),\qquad
 y=(-1,3,1,0),\qquad f=\left(\frac34,-\frac54,0,0\right).
\end{equation*}
These strings are nonintersecting since their third coordinates differ,
and $e\cdot f=5/4>1$. Taking
\begin{equation*}
 s_-=0,\quad t_-=3,\qquad s_+=3,\quad t_+=0,
\end{equation*}
we obtain
\begin{equation*}
 v_-=(-1,0,1,0),\qquad
 v_+=\left(\frac54,-\frac34,1,0\right),
\end{equation*}
which are PDN and FDN, respectively. Thus the strings are incomparable.
Nevertheless, for every $s,t\geq0$,
\begin{equation*}
 v_-\cdot(\Delta+sf-te)=-\frac34s\leq0,\qquad
 v_+\cdot(\Delta+sf-te)=-\frac34t\leq0.
\end{equation*}
Therefore neither $\mathcal{T}^-(S)$ nor $\mathcal{T}^+(S)$ meets $S'$.
Notice that $s_+>s_-$ but $t_+<t_-$.

More generally, keep these directions and take $y=(-a,b,1,0)$.
All four possibilities occur for incomparable pairs with the same
value $e\cdot f=5/4$:
\begin{equation*}
\begin{array}{c|c|c|c}
a&b&S'\cap\mathcal{T}^+(S)\neq\varnothing
   &S'\cap\mathcal{T}^-(S)\neq\varnothing\\\hline
1&3&\text{no}&\text{no}\\
1&4&\text{yes}&\text{no}\\
8/5&4&\text{no}&\text{yes}\\
6/5&4&\text{yes}&\text{yes}
\end{array}
\end{equation*}
To verify the table, choose $s_-=0$, $t_-=b$, $t_+=0$ and
$s_+=(5b-3a)/4$. The resulting causal differences are
\begin{equation*}
 v_-=(-a,0,1,0),\qquad
 v_+=\left(\frac{5(3b-5a)}{16},
             -\frac{3(3b-5a)}{16},1,0\right),
\end{equation*}
with the respective past and future orientations and squared norms
\begin{equation*}
 v_-^2=a^2-1,\qquad v_+^2=\frac{(3b-5a)^2}{16}-1.
\end{equation*}
When $a=1$, the identity
$v_-\cdot(\Delta+sf-te)=-3s/4\leq0$ excludes all PDT differences.
When $3b-5a=4$, the identity
$v_+\cdot(\Delta+sf-te)=-3t/4\leq0$ excludes all FDT differences.
The other entries follow from the positive squared norms above.
Here the symbols $v_\pm$ allow timelike as well as null witnesses.

Nor is the alternative in Lemma~\ref{timelike-increments} exclusive
when $e\cdot f<-1$. To see this, choose
\begin{equation*}
 e=(0,1,0,0),\quad f=\left(\frac34,\frac54,0,0\right),
 \quad x=(0,0,0,0),\quad y=(-a,0,1,0),\quad a\geq1.
\end{equation*}
At $s=t=0$ the difference is $(-a,0,1,0)$, while $t=5s/4$ gives
\begin{equation*}
 \Delta+sf-te=\left(-a+\frac34s,0,1,0\right),
\end{equation*}
which is FDT for sufficiently large $s$. If $a=1$, there is no PDT
difference: its time component is at least $-1$ and its third
component equals $1$. If $a>1$, the difference at $s=t=0$ is PDT,
so both time cones are intersected. Time reversal gives the
example with only the past time cone intersected.
\end{example}

The preceding examples show that incomparability
does not, in general, imply the existence of
timelike differences of both time orientations.
In particular, the causal character of the direction
plane alone does not determine the manner in which
the two oriented causal cones are intersected.
This distinction will be essential when we investigate
the stability of incomparable configurations in
Section \ref{sec3.3}.

We now return to the converse of Lemma \ref{incomp-nohyp}.
Our aim is to determine under which conditions
comparability guarantees the existence of a
spacelike hyperplane containing one string and
disjoint from the other. Guided by the classification
of the direction planes and their corresponding
difference cones, we consider first the spacelike
case and subsequently the timelike case with
$e\cdot f>1$.

\begin{lemma}\label{rcase}
Let
$S=x+[0,\infty)e$ and $S'=y+[0,\infty)f$
be two nonintersecting and noncollinear spacelike strings, and suppose that $W:=\spn\{e,f\}$ is a spacelike two-plane. Then either there exists a spacelike hyperplane $\Sigma\supset S$ such that $\Sigma\cap S'=\varnothing$ or there exists a spacelike hyperplane $\Sigma'\supset S'$ such that $\Sigma'\cap S=\varnothing$.
\end{lemma}

\begin{proof}
    In this case, $\spn \{e,f\}^\perp\simeq\mathbb{R}^{1,1}$. Writing $\Delta=\Delta_{\parallel}+\Delta_\perp$ with $\Delta_\perp, \tilde{u}\in\spn \{e,f\}^\perp$ where $\tilde{u}$ is an FDT vector, and $\Delta_{\parallel}\in\spn \{e,f\}$ we have $\tilde{u}\cdot (y+sf-x-te)=\tilde{u}\cdot \Delta_\perp+ \tilde{u}\cdot (\Delta_\parallel+v(s,t))=\tilde{u}\cdot \Delta_\perp$, where $v(s,t):=sf-te$. Let us first treat the cases where $\Delta_\perp\neq0$.  If $\Delta_\perp$ is an FDC vector, then $\tilde{u}\cdot (y+sf-x-te)>0$ for all $s,t\geq 0$ and $(x,\tilde{u})$ determines a spacelike hyperplane $\Sigma$ containing $S$ such that $S'>\Sigma$.  Analogously, if $\Delta_\perp$ is a PDC vector, then $\tilde{u}\cdot (y+sf-x-te)<0$ for all $s,t\geq 0$ and $(x,\tilde{u})$ determines a spacelike hyperplane $\Sigma$ containing $S$ such that $S'<\Sigma$. If $\Delta_\perp$ is spacelike, then there exist FDT vectors $\tilde{u}_1, \tilde{u}_2\in \spn \{e,f\}^\perp$ such that $\tilde{u}_1\cdot \Delta_\perp>0 \ \implies \ \exists\Sigma\supset S: S'>\Sigma$ and analogously $\tilde{u}_2\cdot \Delta_\perp<0 \ \implies \ \exists\widetilde\Sigma\supset S: S'<\widetilde\Sigma$ and particularly $S$ and $S'$ are causally disjoint. In the special case $\Delta_\perp=0$, $\Delta=\Delta_{\parallel}=\alpha e+\beta f$, that is $y-\beta f=x+\alpha e$ for some $\alpha, \beta\in\mathbb{R}$. Since by hypothesis the strings $S$ and $S'$ do not intersect, either $\alpha <0$ or $\beta>0$. Suppose $\beta>0$, then take $u\in e^\perp\cap\mathcal{T}^+$ such that $u\cdot f\neq 0$,  which is always possible since $\{e,f\}$ is by hypothesis linearly independent,  then
    \begin{equation*}
        u\cdot (\Delta+sf-te)=(\beta+s)u\cdot f\neq0,
    \end{equation*}
    having a definite sign equal to the sign of $u\cdot f$ and consequently the spacelike hyperplane defined by $\Sigma:=\{p\in\mathcal{M}: \ u\cdot(p-x)=0\}$ contains $S$ and does not intersect $S'$. Similarly, suppose  $\alpha<0$, then take $v\in f^\perp\cap\mathcal{T}^+$ such that $v\cdot e\neq 0$, then
    \begin{equation*}
        v\cdot (\Delta+sf-te)=(\alpha-t)v\cdot e\neq0,
    \end{equation*}
    having a definite sign opposite to the sign of $v\cdot e$ and consequently the spacelike hyperplane defined by $\Sigma':=\{q\in\mathcal{M}: \ v\cdot(q-y)=0\}$ contains $S'$ and does not intersect $S$.
    
\end{proof}

In the timelike-plane case, $W^\perp$ contains no timelike vector, and we shall instead use the orthogonal complements of the individual string directions. 

\begin{lemma}\label{lcase}
Let $S=x+[0,\infty)e$ and $S'=y+[0,\infty)f$
be two nonintersecting and noncollinear spacelike strings, and suppose that $W:=\spn\{e,f\}$ is a timelike two-plane and $e\cdot f>1$. If $S'\cap\mathcal{C}^-(S)=\varnothing$, then either there exists a spacelike hyperplane $\Sigma\supset S$ such that $\Sigma\cap S'=\varnothing$ or there exists a spacelike hyperplane $\Sigma'\supset S'$ such that $\Sigma'\cap S=\varnothing$.
\end{lemma}

\begin{proof}
Algebraically, our main goal is to either prove the existence of an FDT vector $u\in e^\perp$ such that $u\cdot [(y+sf)-(x+te)]$ has a definite sign or analogously prove the existence of an FDT vector $u'\in f^\perp$ such that $u'\cdot [(x+te)-(y+sf)]$ has a definite sign. Set

    \begin{equation*}
        \Delta:=y-x,\qquad
\gamma:=e\cdot f>1.
    \end{equation*}
Since $\spn\{e\}\oplus e^\perp=\spn\{f\}\oplus f^\perp=\mathbb{R}^{1,3}$, we may use the following decompositions
    
     \begin{equation}\label{decomp}
        \begin{cases}
            &f^e_\perp=f+\gamma e, \quad e^f_\perp=e+\gamma f,\\
            &\Delta^e_\perp=\Delta+(\Delta\cdot e) e, \quad \Delta^f_\perp=\Delta+(\Delta\cdot f) f,
        \end{cases}
    \end{equation}
where evidently $f^e_\perp\cdot e=\Delta^e_\perp\cdot e=0$ and $e^f_\perp\cdot f=\Delta^f_\perp\cdot f=0$. From (\ref{decomp}) we get that $(f^e_\perp)^2=(e^f_\perp)^2=\gamma^2-1>0$ and $f^e_\perp\cdot e^f_\perp= \gamma(\gamma^2-1)>0$, hence $f^e_\perp$ and $e^f_\perp$ are timelike vectors with the same time orientations. Moreover, letting $u\in e^\perp \cap\mathcal{T}^+$ we have
\begin{equation}\label{bbb}
    u\cdot [(y+sf)-(x+te)]=u\cdot\Delta^e_\perp+ su\cdot f^e_\perp
\end{equation}
Since the conclusion and all the hypotheses are invariant under
time reversal combined with the interchange of $S$ and $S'$,
we may assume, without loss of generality, that
$e^f_\perp$ and $f^e_\perp$ are future-directed timelike
vectors. Then $u\cdot f^e_\perp>0$ and the affine function defined in (\ref{bbb}) can be made strictly positive for some particular $u$, unless $u\cdot\Delta^e_\perp\leq 0$ for every $u\in e^\perp \cap\mathcal{T}^+$. However, in this case, either $\Delta^e_\perp$ is a past-directed causal vector or $\Delta^e_\perp=0$ and we may treat the two cases separately. Note that the case $\Delta=\Delta^e_\perp$ would also make the affine function in (\ref{bbb}) strictly positive for a certain $u$, unless $\Delta$ is past-directed causal, which is excluded by the hypothesis $S'\cap\mathcal{C}^-(S)=\varnothing$.
\begin{enumerate}[label=\roman*)]
    \item $\bm{\Delta^e_\perp=0}$. In this case, $\Delta=-(\Delta\cdot e)e$ and consequently $y=x-(\Delta\cdot e)e$ and since by hypothesis $S\cap S'=\varnothing$, we must have $\Delta\cdot e>0$. Therefore,
     \begin{equation*}
\begin{split}
e^f_\perp\cdot [(x+te)-(y+sf)] & = e^f_\perp\cdot (-\Delta+te) \\
 & =  (\Delta\cdot e +t)e^f_\perp\cdot e \\
 & =  (\Delta\cdot e +t)(\gamma^2-1)>0  \quad \forall s,t\geq0.
\end{split}
\end{equation*}
Therefore, the spacelike hyperplane defined by $\Sigma':=\{p\in\mathcal{M}: \ e^f_\perp\cdot(p-y)=0\}$ contains $S'$ and does not intersect $S$.
\item $\bm{\Delta^e_\perp}$ \textbf{past-directed causal}. In this case, write $A:=\Delta\cdot f$ and $B:=\Delta\cdot e$. We first claim that $B>0$. Indeed, if $B\leq0$, choosing $t=-B\geq0$ yields $\Delta-te=\Delta+Be=\Delta^e_\perp$, which is a past-directed causal vector. This contradicts the hypothesis $S'\cap\mathcal{C}^-(S)=\varnothing$, since $\Delta-te=y-(x+te)$. Hence $B>0$. Moreover, since $f^e_\perp=f+\gamma e$ is an FDT vector and $\Delta^e_\perp$ is a past-directed causal vector we get
    \begin{equation*}
    \begin{split}
0&>f^e_\perp\cdot\Delta^e_\perp\\
&=(f+\gamma e)\cdot(\Delta+Be)=A+\gamma B.
\end{split}
\end{equation*}
Consequently,
\begin{equation*}
    B+\gamma A
<B-\gamma^2B
=-(\gamma^2-1)B<0.
\end{equation*}

Now, recalling that $e^f_\perp=e+\gamma f\in f^\perp\cap\mathcal{T}^+$ we get 
\begin{equation*}
e^f_\perp\cdot\Delta^f_\perp
=(e+\gamma f)\cdot(\Delta+Af)=B+\gamma A<0.
\end{equation*}
Furthermore, $e^f_\perp\cdot e=\gamma^2-1>0$. Therefore, for every $s,t\geq0$,
\begin{equation*}
e^f_\perp\cdot[(x+te)-(y+sf)]=-e^f_\perp\cdot\Delta^f_\perp+t(e^f_\perp\cdot e)>0 \quad \forall s,t\geq0.
\end{equation*}
Thus, the spacelike hyperplane defined by $\Sigma':=\{p\in\mathcal{M}:
e^f_\perp\cdot(p-y)=0\}$ 
contains $S'$ and does not intersect $S$.
\end{enumerate}
    
\end{proof}

The previous lemmas establish that, in the direction
regimes considered so far, comparability guarantees
the existence of a spacelike hyperplane containing
one string and disjoint from the other. One might
therefore expect the converse of Lemma \ref{incomp-nohyp} to hold
for arbitrary nonintersecting, noncollinear strings.

We shall say that a pair of strings has
\textit{universal incidence} if every spacelike
hyperplane containing either string intersects the
other. The following example shows that universal
incidence may occur even when the two strings admit
a strict spacelike separator. Thus, the obstruction
to finding a containing hyperplane disjoint from the
other string is not necessarily an obstruction to
separation.

\begin{figure}[!htbp]
\centering
\includegraphics[width=\linewidth]{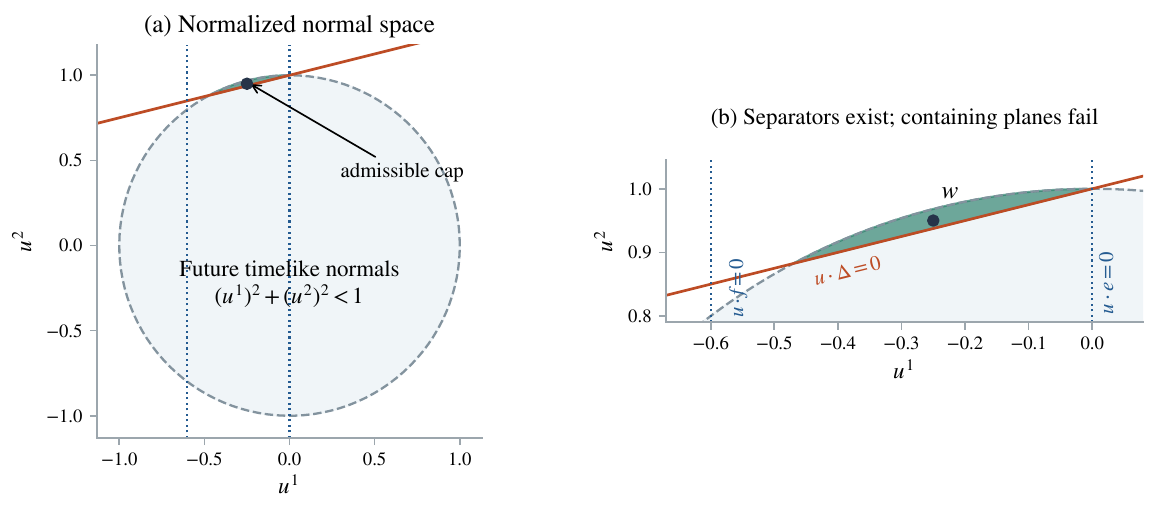}
\caption{The separating normals for the strings in Example \ref{lor-counter}. Normalize future-directed timelike normals by $u^0=1$ and first take $u^3=0$. The open disk $(u^1)^2+(u^2)^2<1$ parametrizes these normals. The green region consists of those satisfying $-3/5\leq u^1\leq0$ and $u^2>1+u^1/4$; each determines, for a suitable affine offset, a spacelike hyperplane $\Sigma$ with $S>\Sigma>S'$. It contains the normal $w=(1,-1/4,19/20,0)$ from Example~\ref{lor-counter}. The loci $u\cdot e=0$ and $u\cdot f=0$ do not meet this region. The illustration in (b) enlarges the green region; the dashed circle consists of null normals and is excluded. Allowing $u^3\neq0$ does not enlarge the region of possible pairs $(u^1,u^2)$, since $e$, $f$ and $\Delta$ have vanishing fourth coordinate.}
\label{fig:07_dual_normal_obstruction}
\end{figure}

\begin{example}\label{lor-counter} Let $x=(0,0,0,0)$, $ e=(0,1,0,0)$, $f=\left(-3/4,5/4,0,0\right)$, and $ y=\Delta=\left(1,-1/4,1,0\right)$.
%\begin{equation*}
%    x=(0,0,0,0),\qquad e=(0,1,0,0),\qquad f=\left(-\frac{3}{4},\frac{5}{4},0,0\right),\qquad
% y=\Delta=\left(1,-\frac{1}{4},1,0\right).
%\end{equation*}
Then $e^2=f^2=-1$ and $e\cdot f=-5/4$, and the strings $S=[0,\infty)e$ and $S'=y+[0,\infty)f$ are nonintersecting since their third coordinates differ. Let $w=\left(1,-1/4,19/20,0\right)$.
%\begin{equation*}
%    w=\left(1,-\frac{1}{4},\frac{19}{20},0\right).
%\end{equation*}
Since $w^2=7/200>0$, $w$ is an FDT vector. Moreover, $w\cdot e=1/4$, $ w\cdot f=-7/16$, and $w\cdot\Delta=-1/80$.
%\begin{equation*}
%    w\cdot e=\frac{1}{4},\qquad w\cdot f=-\frac{7}{16},\qquad
% w\cdot\Delta=-\frac{1}{80}.
%\end{equation*}
Consequently, the spacelike hyperplane $\Sigma:=\{z\in\mathcal{M}:w\cdot z=-1/160\}$ satisfies $S>\Sigma>S'$, and in particular $S\later S'$.

Let now $u\in e^\perp\cap\mathcal{T}^+$. Since $u^1=0$, we have $u\cdot\Delta=u^0-u^2>0$ and $u\cdot f=-3u^0/4<0$. Thus, the function $s\mapsto u\cdot(\Delta+sf)$ vanishes at some $s_0>0$ and every spacelike hyperplane containing $S$ intersects $S'$. For the converse incidence, let $u'\in f^\perp\cap\mathcal{T}^+$. Then $(u')^1=-3(u')^0/5$, hence $u'\cdot e=3(u')^0/5>0$. Furthermore,

\begin{equation*}
    \Delta^f_\perp=\Delta+(\Delta\cdot f)f
 =\left(\frac{85}{64},-\frac{51}{64},1,0\right),\qquad
 (\Delta^f_\perp)^2=\frac{33}{256}>0,
\end{equation*}
so $\Delta^f_\perp$ is an FDT vector and $u'\cdot\Delta=u'\cdot\Delta^f_\perp>0$. Therefore, $t\mapsto u'\cdot(-\Delta+te)$ also vanishes at a positive parameter and every spacelike hyperplane containing $S'$ intersects $S$.

We have therefore constructed two noncollinear comparable strings which are separable by a spacelike hyperplane, but for which every spacelike hyperplane containing either string intersects the other. Interchanging $S$ and $S'$ gives the orientation of the causal-ordering hypothesis in Lemma~\ref{lcase}. Hence its conclusion cannot be extended to the case $e\cdot f<-1$ in general. The separating normals in this example form the region displayed in Figure~\ref{fig:07_dual_normal_obstruction}.
\end{example}

As noted above, Example \ref{lor-counter} shows that universal incidence does not
necessarily prevent separation by a spacelike
hyperplane. Nevertheless, the strings in that
example are both comparable and separable.

A more substantial obstruction occurs when two
strings are comparable but cannot be separated
by any spacelike hyperplane. We shall see that
such configurations arise in the degenerate case
for the direction plane $W=\spn\{e,f\}$.
The following example exhibits this phenomenon.

%\newpage
\begin{example}\label{deg-counter} Let $S=x+[0,\infty)e$ and $S'=y+[0,\infty)f$ be nonintersecting and noncollinear spacelike strings, and let $W:=\spn\{e,f\}$. If $W$ is null, the condition $S'\cap\mathcal{C}^-(S)=\varnothing$ does not, in general, imply the existence of a spacelike hyperplane containing one of the strings and disjoint from the other. More precisely, there exist nonintersecting spacelike strings $S,S'$ such
that $S'\cap\mathcal{C}^-(S)=\varnothing$, while every spacelike hyperplane containing $S$ intersects $S'$ and every spacelike hyperplane containing $S'$ intersects $S$. The pair constructed below is also inseparable by spacelike hyperplanes.

\end{example}

\begin{figure}[!htbp]
\centering
\includegraphics[width=\linewidth]{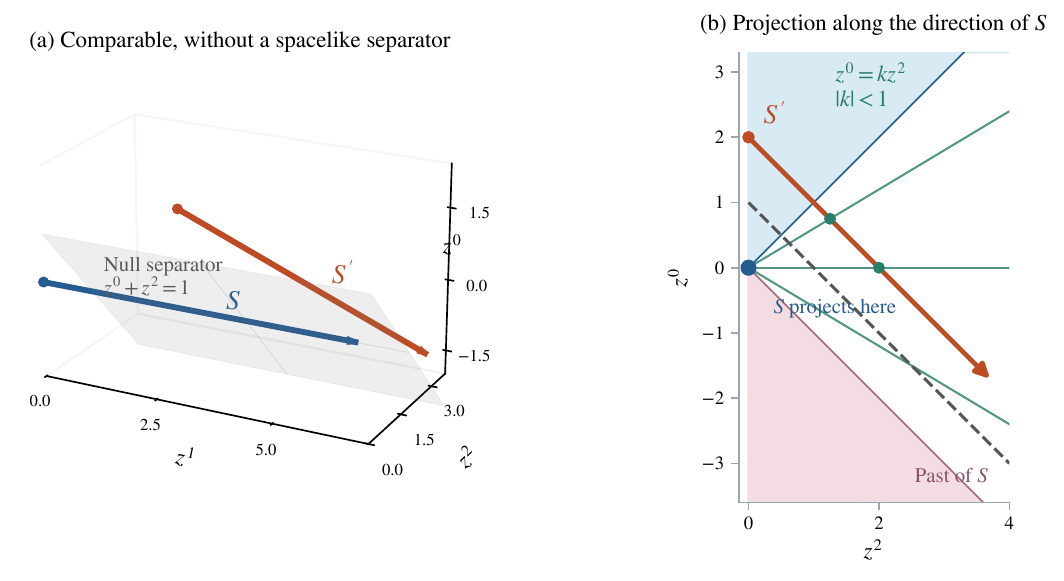}
\caption{The strings in  Example \ref{deg-counter}: $S=[0,\infty)\tilde e$ and $S'=y+[0,\infty)\tilde f$, with $\tilde e=(0,1,0,0)$, $\tilde f=(-1,1,1,0)$ and $y=(2,3,0,0)$. They satisfy $S'\later S$ but cannot be separated by a spacelike hyperplane. The grey plane is the trace, in $z^3=0$, of the null hyperplane $z^0+z^2=1$, which does separate the strings. Illustration (b) projects along $\tilde e$, so that all of $S$ projects to the origin. Each line $z^0=kz^2$, $|k|<1$, represents the trace of a spacelike hyperplane containing $S$ and meets $S'$ at $s=2/(1+k)$. The blue and rose regions show the projections of $\mathcal{C}^+(S)$ and $\mathcal{C}^-(S)$ in the displayed slice. Both contain the projected origin. The dashed grey line is the trace of the null separator $z^0+z^2=1$.}
\label{fig:04_no_spacelike_separator}
\end{figure}

\begin{proof}

Since $W=\spn\{e,f\}$ is two-dimensional and degenerate, from equation \eqref{Gram}, $e\cdot f=\varepsilon$, $\varepsilon\in\{+1,-1\}$. Moreover, setting $n:=f+\varepsilon e$ we have 
\begin{equation*}
    n^2=0, \quad n\cdot e=n\cdot f=0,
\end{equation*}
hence $n$ is a null vector in $W\cap W^\perp\neq\{0\}$. Let us choose $\tilde{e}=(0,1,0,0)$ and $\tilde{n}=(-1,0,1,0)$, which is a PDN vector, and set $\varepsilon=-1$, then $\tilde{f}=\tilde{e}+\tilde{n}=(-1,1,1,0)$. Thus
\begin{equation}\label{deg}
    \tilde{e}^2=\tilde{f}^2=-1,
\qquad
\tilde{e}\cdot \tilde{f}=-1.
\end{equation}

Thus $W:=\spn\{\tilde{e},\tilde{f}\}$ is a degenerate two-dimensional subspace and the equalities in (\ref{deg}) are satisfied. Moreover, let $x=(0,0,0,0)$, $y=(2,3,0,0)$, then $\Delta:=y-x=(2,3,0,0)$ and consider the strings $S=[0,\infty)\tilde{e}$ and $S'=y+[0,\infty)\tilde{f}$. We must show that these specific strings satisfy the hypotheses of the example, which are non-intersection, non-collinearity, and that $S'$ does not meet the causal past of $S$. Since non-collinearity is straightforward from the definitions of $\tilde{e}$ and $\tilde{f}$, we first show that $S$ and $S'$ are nonintersecting. A difference between
a point of $S'$ and a point of $S$ is given by

\begin{equation*}
    \begin{aligned}
\Delta+s\tilde{f}-t\tilde{e}
&=(2,3,0,0)+s(-1,1,1,0)-t(0,1,0,0),\\
&=(2-s,3+s-t,s,0),\\
&\neq (0,0,0,0) \ \forall s,t\in[0,\infty).
\end{aligned}
\end{equation*}

Hence $S\cap S'=\varnothing$. We next prove that $S'\cap\mathcal{C}^-(S)=\varnothing$. For $s,t\geq0$, set $r(s,t):=\Delta+s\tilde{f}-t\tilde{e}$, then

\begin{equation*}
    \begin{aligned}
r(s,t)^2
&=(2-s)^2-(3+s-t)^2-s^2\\
&=4-4s-(3+s-t)^2.
\end{aligned}
\end{equation*}

If $s>1$, then $r(s,t)^2<0$ and $r(s,t)$ is spacelike. However, if $0\leq s\leq 1$, its time component is $r(s,t)^0=2-s>0$. Therefore, whenever $r(s,t)$ is causal, it is future-directed.
Consequently, $r(s,t)\notin\mathcal{C}^- \ \forall s,t\geq0$, that is $S'\cap\mathcal{C}^-(S)=\varnothing$. We now show that every spacelike hyperplane containing $S$ intersects
$S'$. Let $u\in \tilde{e}^\perp\cap\mathcal{T}^+$ and set the affine function $\varphi_u: [0,\infty)\rightarrow\mathbb{R}$ where $\varphi_u(s):=u\cdot (\Delta +s\tilde{f}-t\tilde{e})$ then 

 \begin{equation*}
\begin{split}
\varphi_u(s) & = u\cdot\Delta +s u\cdot \tilde{f} \\
 & = u\cdot\Delta+s u\cdot \tilde{n} 
\end{split}
\end{equation*}
However, since $u\cdot \tilde{e}=0$, we may write $u=(u^0,0,u^2,u^3)$ and consequently $u\cdot\Delta=(u^0,0,u^2,u^3)\cdot (2,3,0,0)=2u^0>0$. Moreover, since $\tilde{n}$ and $u$ are PDN and FDT vectors, respectively, $u\cdot \tilde{n}<0$. Thus, since $\operatorname{sgn}( u\cdot\Delta)=-\operatorname{sgn}( u\cdot \tilde{n})$,  $\varphi_u$ vanishes at some $s_0\in(0,\infty)$ and since $u$ is an arbitrary FDT vector in $\tilde{e}^\perp$, for every spacelike hyperplane containing $S$, $\Sigma_S$, determined by $u$, $\Sigma_S\cap S'\neq\varnothing$. 

Finally, we prove the analogous statement with $S$ and $S'$ exchanged. Let $u'\in \tilde{f}^\perp\cap\mathcal{T}^+$ and set the affine function $\theta_{u'}: [0,\infty)\rightarrow\mathbb{R}$ where $\theta_{u'}(t):=u'\cdot (-\Delta +t\tilde{e} -s\tilde{f})$. Since $\mathbb{R}^{1,3}=\tilde{f}^\perp\oplus\mathbb{R}\tilde{f}$ we may decompose $\Delta$ as $\Delta=\Delta_\perp^{\tilde{f}}-(\Delta\cdot \tilde{f})\tilde{f}$. For our specific case, $\Delta\cdot \tilde{f}=(2,3,0,0)\cdot(-1,1,1,0)=-5$ and $\Delta_\perp^{\tilde{f}}=(2,3,0,0)-5(-1,1,1,0)=(7,-2,-5,0)$ which is an FDT vector and we obtain

\begin{equation*}
    \theta_{u'}(t):=-u'\cdot\Delta_\perp^{\tilde{f}}-tu'\cdot\tilde{n}.
\end{equation*}

Since $\operatorname{sgn}(u'\cdot\Delta_\perp^{\tilde{f}})=-\operatorname{sgn}(u'\cdot\tilde{n})$,  $\theta_{u'}$ vanishes at some $t_0\in(0,\infty)$ and since $u'$ is an arbitrary FDT vector in $\tilde{f}^\perp$, for every spacelike hyperplane containing $S'$, $\Sigma_{S'}$, determined by $u'$, $\Sigma_{S'}\cap S\neq\varnothing$. 

We have therefore constructed two nonintersecting and noncollinear spacelike strings satisfying $S'\cap\mathcal{C}^-(S)=\varnothing$, but for which neither string admits a containing spacelike hyperplane disjoint from the other. 

Moreover, there is no spacelike hyperplane separating $S$ and $S'$. Indeed, assume first that $S'>\Sigma>S$ and let $u=(u^0,u^1,u^2,u^3)$ be a future-directed timelike normal of $\Sigma$. Since both strings are unbounded, we must have $u\cdot\tilde e\leq0$ and $u\cdot\tilde f\geq0$. However, the first inequality gives $u^1\geq0$, whereas $u\cdot\tilde f=-u^0-u^1-u^2<0$, since $u^0>|u^2|$. This is a contradiction. On the other hand, $S>\Sigma>S'$ is impossible because $y-3\tilde e=(2,0,0,0)$ is future-directed timelike. Nevertheless, the null hyperplane $\{z\in\mathcal{M}:z^0+z^2=1\}$ separates the strings, since $z^0+z^2=0$ on $S$ and $z^0+z^2=2$ on $S'$. This distinction is illustrated in Figure~\ref{fig:04_no_spacelike_separator}.
\end{proof}

Although the degeneracy of the direction plane
is essential in the preceding example, Lemma \ref{cones}
shows that the two degenerate cases $e\cdot f=-1$
and $e\cdot f=1$ have different geometric
properties. In the former case, the cone $C$
contains a null string, whereas in the latter it
is spacelike. We shall now show that, in the
case $e\cdot f=1$, universal incidence cannot
occur for nonintersecting strings with linearly
independent directions.
%\newpage

\begin{lemma}\label{positive-null}
Let $S,S'$ be nonintersecting strings with linearly independent directions satisfying $e\cdot f=1$. There exists a spacelike hyperplane containing one string and disjoint from the other.
\end{lemma}
\begin{proof}
Suppose on the contrary that every spacelike hyperplane containing either string intersects the other. Set $\Delta=y-x$ and $n=e+f$. Then $n$ is nonzero and null, with $n\cdot e=n\cdot f=0$. Reversing the time orientation if necessary, assume that $n$ is future-directed. For every $u\in e^\perp\cap\mathcal{T}^+$, we have $u\cdot f=u\cdot(f+e)=u\cdot n>0$, since $n$ is future-directed null. Moreover, every spacelike hyperplane containing $S$ intersects $S'$, so the affine function $\varphi_u(s):=u\cdot\Delta+s(u\cdot f)$ has a zero for some $s\geq0$. Its slope is positive, and consequently $u\cdot\Delta_\perp^e=u\cdot\Delta\leq0$ for every $u\in e^\perp\cap\mathcal{T}^+$. Since $\Delta_\perp^e\in e^\perp$ and $e^\perp$ is Lorentzian, this implies that $\Delta_\perp^e$
is past-directed causal or zero. 
Similarly, for every $v\in f^\perp\cap\mathcal{T}^+$, we have $v\cdot e=v\cdot(e+f)=v\cdot n>0$. Every spacelike hyperplane containing $S'$ intersects $S$, so the affine function $\theta_v(t):=-v\cdot\Delta+t(v\cdot e)$ has a zero for some $t\geq0$. Its slope is also
positive, hence $-v\cdot\Delta\leq0$, that is, $v\cdot\Delta_\perp^f=v\cdot\Delta\geq0$ for every $v\in f^\perp\cap\mathcal{T}^+$. Therefore $\Delta_\perp^f$ is future-directed causal or zero.

Finally, since $n\cdot e=n\cdot f=0$, we obtain

\begin{equation}\label{ddd}
\begin{aligned}
    n\cdot\Delta_\perp^e
&=n\cdot\bigl(\Delta+(\Delta\cdot e)e\bigr)\\
&=n\cdot\Delta\\
&=n\cdot\bigl(\Delta+(\Delta\cdot f)f\bigr)\\
&=n\cdot\Delta_\perp^f.
\end{aligned}  
\end{equation}

The left-hand side of equation (\ref{ddd}) is nonpositive and the right-hand side is nonnegative, so both vanish. However, a causal vector orthogonal to a null vector is proportional to it. Hence
\begin{equation*}
    \Delta_\perp^e=-\lambda n,\qquad
\Delta_\perp^f=\mu n,
\qquad \lambda,\mu\geq0.
\end{equation*}

Subtracting the two identities and using the linear independence
of $e,f$ gives $\Delta\cdot e=-(\lambda+\mu)$. Hence
\begin{equation*}
 \Delta=(\lambda+\mu)e-\lambda(e+f)=\mu e-\lambda f.
\end{equation*}
It follows that $x+\mu e=y+\lambda f$. Since $\lambda,\mu\geq0$,
the strings intersect, a contradiction. 
\end{proof}
The preceding lemmas give a containing hyperplane in three direction regimes. We now relate this property to separation by a spacelike hyperplane.

\begin{prop}\label{mainthm}
Let $S=x+[0,\infty)e$ and $S'=y+[0,\infty)f$ be two nonintersecting, noncollinear spacelike strings. If there exists a spacelike hyperplane containing one of the strings and not intersecting the other, then the strings
are spacelike hyperplane separable. Conversely, if the subspace $W:=\spn\{e,f\}$ is a spacelike two-plane, or if $e\cdot f\geq1$, then the existence of a spacelike hyperplane separating the strings implies the existence of a spacelike hyperplane containing one of the strings and not intersecting the other.
\end{prop}

\begin{proof}
    Let $S=x+[0,\infty)e$ and $S'=y+[0,\infty)f$ be two nonintersecting spacelike strings. Let us first assume that there exists a spacelike hyperplane containing one of the strings and not intersecting the other and construct a separating spacelike hyperplane $\tilde{\Sigma}$ between $S$ and $S'$. Without any loss of generality, assume there exists a spacelike hyperplane $\Sigma_S$ containing $S$ such that $\Sigma_S\cap S'=\varnothing$. Let $u$ be a future-directed normal of $\Sigma_S$. Then $u\cdot e=0$ and $\Sigma_S=\{q\in\mathcal{M}: \ u\cdot (q-x)=0\}$. Now consider the affine function $\varphi_u:[0,\infty)\rightarrow\mathbb{R}$ given by $\varphi_u(s):=u\cdot (y+sf-x-te)=u\cdot (y-x)+su\cdot f$. Since $\Sigma_S\cap S'=\varnothing$, $\varphi_u$ never vanishes for $s\geq 0$ and hence by continuity it has a definite sign. Assume that $\varphi_u(s)>0$ for all $s\geq 0$. In particular, $\varphi_u(0)=u\cdot (y-x)>0$ and $u\cdot f\geq0$.  Consider the translated hyperplane $\widetilde{\Sigma}:=\Sigma_S+\epsilon u=\{q\in\mathcal{M}: u\cdot (q-(x+\epsilon u))=0\}$, then $u\cdot (y+sf-x-\epsilon u)=\varphi_u(s)-\epsilon u^2$ and choosing $0<\epsilon<\frac{\varphi_u(0)}{u^2}$, which has a positive upper bound since $u^2>0$, implies both $u\cdot (y+sf-x-\epsilon u)>0$ and $u\cdot (x+te-(x+\epsilon u))=-\epsilon u^2<0$, hence $S'>\widetilde{\Sigma} >S$. On the other hand, if $\varphi_u(s)<0$ for all $s\geq0$, then $\varphi_u(0)<0$ and $u\cdot f\leq0$. In this case, choosing $0<\varepsilon<\frac{-\varphi_u(0)}{u^2}$ and translating $\Sigma_S$ by $-\varepsilon u$, we obtain $S>\widetilde\Sigma>S'$. Thus, in either case, the strings are separable.

    Now for the converse, assume there exists a spacelike hyperplane separating the two strings and we shall prove that there exists a spacelike hyperplane containing one of the strings and missing the other. Without any loss of generality, assume $S'>\Sigma>S$. Let $u$ be an FDT vector associated to $\Sigma\ni p$, then

    \begin{equation*}
        u\cdot(y+sf-p)>0, \quad u\cdot(x+te-p)<0 \quad \forall t,s\geq0.
    \end{equation*}
Subtracting these inequalities gives
\begin{equation*}
    u\cdot[(y+sf)-(x+te)]>0 \quad \forall t,s\geq0,
\end{equation*}
which implies $(y+sf)-(x+te)\notin\mathcal{C}^-$ for all $t,s\geq0$ and consequently $S'\later S$. For independent directions, Lemmas~\ref{rcase}, \ref{lcase} and \ref{positive-null} now give the required containing hyperplane. For dependent directions the assertion follows from Lemma~\ref{lin-dep} and noncollinearity.
 
\end{proof}

\begin{figure}[!htbp]
\centering
\includegraphics[width=\linewidth]{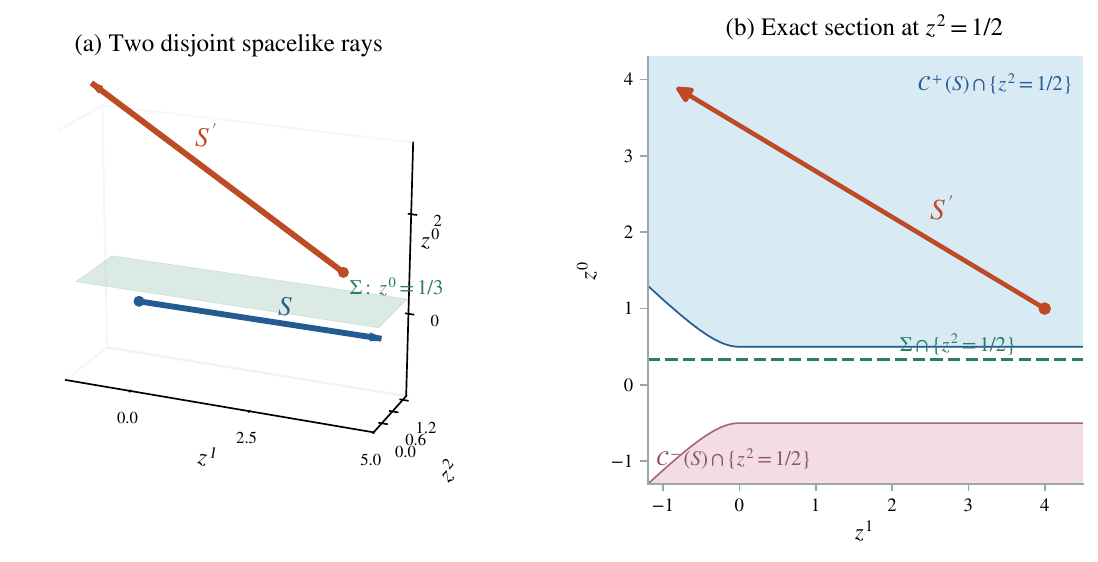}
\caption{Two comparable strings separated by a spacelike hyperplane. Take $x=0$, $e=(0,1,0,0)$, $y=(1,4,1/2,0)$ and $f=(3/4,-5/4,0,0)$. For $S=x+[0,\infty)e$ and $S'=y+[0,\infty)f$, the hyperplane $\Sigma=\{z\in\mathcal{M}:z^0=1/3\}$ satisfies $S'>\Sigma>S$, and consequently $S'\later S$. Figure (a) displays the slice $z^3=0$, while figure (b) shows the section $z^2=1/2$, $z^3=0$, of $\mathcal{C}^\pm(S)$ and the trace of $\Sigma$. In particular, $S'\cap\mathcal{C}^-(S)=\varnothing$.}
\label{fig:02_comparable}
\end{figure}

A comparable pair lying on opposite sides of a spacelike hyperplane is shown in Figure \ref{fig:02_comparable}.

We are now in a position to identify direction
regimes in which universal incidence provides
a complete characterization of incomparability.
Combining Lemma \ref{incomp-nohyp} with the results established
for spacelike, timelike and degenerate direction
planes, we obtain the following equivalence.
The counterexamples discussed above show why
the restrictions on the string directions cannot
simply be omitted.

\begin{thm}\label{incidence-thm}
    Let $S=x+[0,\infty)e$ and $S'=y+[0,\infty)f$ be two nonintersecting and noncollinear spacelike strings, and suppose that $W:=\spn\{e,f\}$ is a spacelike two-plane, or that $e\cdot f\geq1$. Then $S$ and $S'$ are incomparable if and only if every spacelike hyperplane containing $S$ intersects $S'$ and every spacelike hyperplane containing $S'$ intersects $S$.
\end{thm}

\begin{proof}
The forward implication follows directly from Lemma \ref{incomp-nohyp}. For the converse, we proceed by contraposition. Suppose that $S$ and $S'$ are comparable. Then either $S'\cap\mathcal{C}^-(S)=\varnothing$ or $S\cap\mathcal{C}^-(S')=\varnothing$. For independent directions, apply Lemma~\ref{rcase}, \ref{lcase} or \ref{positive-null}, exchanging the two strings when necessary. For dependent directions use Lemma~\ref{lin-dep} and noncollinearity. In all cases one obtains a spacelike hyperplane containing one string and disjoint from the other.
\end{proof}

Theorem \ref{incidence-thm} leaves open the behavior of comparable
pairs with universal incidence in the timelike
direction regime $e\cdot f<-1$. Example \ref{lor-counter} has
shown that separation is possible in this regime
even though no spacelike hyperplane containing
either string avoids the other.

We shall now characterize the normals of all
spacelike separators for such configurations.
Moreover, we show that the phenomenon exhibited
in Example \ref{lor-counter} is not confined to a particular
configuration, but persists under sufficiently
small perturbations of the strings.

\begin{prop}\label{all-separators}
Let the nonintersecting strings $S,S'$ be comparable, with $\gamma=e\cdot f<-1$, and assume that every spacelike hyperplane containing either string intersects the other. Choose the time orientation so that $f-e$ is future-directed. Then $S'\succ S$. A vector $v_0\in\mathcal{T}^+$ is the normal of a separating hyperplane in this orientation if and only if $v_0\cdot\Delta>0$. Every such normal satisfies $v_0\cdot e<0$ and $v_0\cdot f>0$.  Moreover, the set of separable pairs with universal incidence and
$e\cdot f<-1$ has nonempty interior in $(\mathcal{M}\times H)^2$, where $H:=\{e\in\mathbb{R}^{1,3}: \ e^2=-1\}$. 
\end{prop}

\begin{proof}
As in the proof of Lemma~\ref{lcase}, set
\begin{equation*}
    f_\perp^e=f+\gamma e,\qquad
e_\perp^f=e+\gamma f.
\end{equation*}
These are timelike vectors with opposite time orientations.
Since $f-e$ is future-directed, its pairing with any $u\in e^\perp\cap\mathcal{T}^+$ is positive. Consequently $f_\perp^e$ is future-directed and $e_\perp^f$
is past-directed. Thus, for every $u\in e^\perp\cap\mathcal{T}^+$, we have $u\cdot f>0$. Since every spacelike hyperplane containing $S$ intersects $S'$, the affine function $\varphi_u: [0,\infty)\rightarrow\mathbb{R}$ given by $\varphi_u(s):=u\cdot\Delta+s(u\cdot f)$ has a zero for $s\geq0$, and consequently $u\cdot\Delta\leq0$. Thus, since $\Delta_\perp^e=\Delta+(\Delta\cdot e)e$ we conclude that $\Delta_\perp^e$ is past-directed causal or zero. Similarly, for every $v\in f^\perp\cap\mathcal{T}^+$,
we have $v\cdot e<0$. Also, the affine function $\theta_v: [0,\infty)\rightarrow\mathbb{R}$ given by $\theta_v(t):=-v\cdot\Delta+t(v\cdot e)$ has a zero for $t\geq0$, and consequently $v\cdot\Delta\leq0$. Therefore $\Delta_\perp^f$ is also past-directed causal or zero.

Choose $u_0\in e^\perp\cap\mathcal{T}^+$. Since $(f-e)^2=-2(\gamma+1)>0$ and $u_0\cdot(f-e)=u_0\cdot f>0$ the vector $f-e$ is future-directed timelike. Thus, for sufficiently large $\lambda>0$,
\begin{equation*}
    (y+\lambda f)-(x+\lambda e)
=\Delta+\lambda(f-e)
\end{equation*}
is future-directed timelike. Comparability therefore
implies $S'\cap\mathcal{C}^-(S)=\varnothing$.

Recall that we have already proved that
$\Delta_\perp^e$ and $\Delta_\perp^f$ are
past-directed causal or zero. In this case we must have both $\Delta\cdot e>0$ and $\Delta\cdot f<0$. Indeed, if $\Delta\cdot e\leq0$, then $t_0:=-\Delta\cdot e\geq0$
is an admissible string parameter and
\begin{equation*}
    y-(x+t_0e)=\Delta-t_0e=\Delta+(\Delta\cdot e)e=\Delta_\perp^e.
\end{equation*}

If this vector is nonzero, it contradicts
$S'\cap\mathcal{C}^-(S)=\varnothing$, on the other hand, if it is zero,
the strings intersect. Therefore $\Delta\cdot e>0$. Similarly, if $\Delta\cdot f\geq0$, choosing
$s_0:=\Delta\cdot f\geq0$ gives
\begin{equation*}
    (y+s_0f)-x
=\Delta+s_0f
=\Delta_\perp^f,
\end{equation*}
with the same contradiction. Hence $\Delta\cdot f<0$.

Since $\Delta$ is neither past-directed causal nor
zero, there exists a future-directed timelike
vector $v_0$ such that $v_0\cdot\Delta>0$. Fix any such vector.
Now
\begin{equation*}
    0<v_0\cdot\Delta
=v_0\cdot\Delta_\perp^e-(\Delta\cdot e)(v_0\cdot e)
\end{equation*}
implies $v_0\cdot e<0$, while
\begin{equation*}
    0<v_0\cdot\Delta
=v_0\cdot\Delta_\perp^f-(\Delta\cdot f)(v_0\cdot f)
\end{equation*}
implies $v_0\cdot f>0$. Consequently,
\begin{equation*}
    v_0\cdot(\Delta+sf-te)>0
\qquad\text{for every }s,t\geq0,
\end{equation*}
and any hyperplane $v_0\cdot z=h$ with $v_0\cdot x<h<v_0\cdot y$ separates the strings. Conversely, any normal effecting $S'\succ S$ must satisfy $v_0\cdot\Delta>0$ by \eqref{normal-test}.

It remains to prove the assertion about the open set. Example~\ref{lor-counter}
gives a pair satisfying the hypotheses, with $f-e$ future-directed after
interchanging the strings. For a pair as above, extend both strings backwards
by moving their endpoints to $x_\varepsilon=x-\varepsilon e$ and
$y_\varepsilon=y-\varepsilon f$. The new displacement is
$\Delta_\varepsilon=\Delta-\varepsilon(f-e)$. Since $v_0\cdot\Delta>0$
and $v_0\cdot(f-e)>0$, we still have $v_0\cdot\Delta_\varepsilon>0$
for sufficiently small $\varepsilon>0$. Moreover,
\begin{equation*}
 (\Delta_\varepsilon)_\perp^e=\Delta_\perp^e-\varepsilon f_\perp^e,
 \qquad
 (\Delta_\varepsilon)_\perp^f=\Delta_\perp^f+\varepsilon e_\perp^f.
\end{equation*}
We have shown that $\Delta_\perp^e,\Delta_\perp^f\in\mathcal{C}^-$
and that $-f_\perp^e$ and $e_\perp^f$ are past-directed timelike.
Hence both projections of $\Delta_\varepsilon$ are past-directed timelike.

Fix such an $\varepsilon$. For a variable configuration
$(\widetilde x,\widetilde e;\widetilde y,\widetilde f)$, put
$\widetilde\Delta=\widetilde y-\widetilde x$. Consider the conditions
\begin{equation*}
\begin{gathered}
 \widetilde f-\widetilde e\in\mathcal{T}^+,\qquad
 (\widetilde\Delta)_\perp^{\widetilde e},
 (\widetilde\Delta)_\perp^{\widetilde f}\in\mathcal{T}^-,\\
 v_0\cdot\widetilde\Delta>0,\qquad
 v_0\cdot\widetilde e<0<v_0\cdot\widetilde f .
\end{gathered}
\end{equation*}
They hold at $(x_\varepsilon,e;y_\varepsilon,f)$ and define an open
neighborhood in $(\mathcal{M}\times H)^2$, since the time cones are
open and $a_\perp^g=a+(a\cdot g)g$ depends continuously on both $a$
and $g$. For every pair in this neighborhood,
$(\widetilde f-\widetilde e)^2=-2(1+\widetilde e\cdot\widetilde f)>0$
gives $\widetilde e\cdot\widetilde f<-1$, and \eqref{normal-test}
gives a separating spacelike hyperplane with normal $v_0$.

To check universal incidence, take any FDT normal $u\perp\widetilde e$.
The hyperplane through $\widetilde x$ with normal $u$ meets the other string when
$u\cdot\widetilde\Delta+s(u\cdot\widetilde f)=0$.
The affine function on the left has constant term
$u\cdot(\widetilde\Delta)_\perp^{\widetilde e}<0$ and slope
$u\cdot(\widetilde f-\widetilde e)>0$, so it has a
root $s>0$. For every FDT normal $v\perp\widetilde f$, the corresponding
equation is $-v\cdot\widetilde\Delta+t(v\cdot\widetilde e)=0$.
Here $-v\cdot(\widetilde\Delta)_\perp^{\widetilde f}>0$ and
$v\cdot\widetilde e=-v\cdot(\widetilde f-\widetilde e)<0$, so there
is a root $t>0$. Thus every spacelike hyperplane containing either
string intersects the other throughout this open neighborhood.

\end{proof}

The foregoing results allow us to distinguish two
different failures of the equivalences suggested
by point localization. On the one hand, universal
incidence may coexist with separability, as shown
by Proposition \ref{all-separators}. On the other hand, comparability
may fail to imply separability, as shown by
Example \ref{deg-counter}.

We now investigate the latter obstruction. By combining the results obtained for the different
causal characters of the direction plane, we shall
show that comparable but inseparable configurations
can occur only in one of the two degenerate
direction regimes.

\begin{thm}\label{exceptional-direction}
Let $S=x+[0,\infty)e$ and $S'=y+[0,\infty)f$ be two
nonintersecting spacelike strings. If $S$ and $S'$ are comparable
and inseparable by spacelike hyperplanes, then
$W:=\spn\{e,f\}$ is degenerate and $e\cdot f=-1$.
\end{thm}

\begin{proof}
Set $\Delta:=y-x$ and $\gamma:=e\cdot f$.
The strings cannot be collinear, since two nonintersecting
collinear strings can be separated by a spacelike hyperplane
through a point of the gap between them.
Indeed, one may choose its timelike normal $u$ so that
$u\cdot e\neq0$.
Moreover, by the contrapositive of the forward implication of
Proposition \ref{mainthm}, inseparability implies
that every spacelike hyperplane containing either string
intersects the other. Also, $e$ and $f$ are linearly independent.
Otherwise, the proof of Lemma~\ref{lin-dep}, in the noncollinear
case, provides a spacelike hyperplane containing one string and
disjoint from the other, contradicting the preceding conclusion.

Lemmas \ref{rcase} and \ref{lcase}, together with
Proposition \ref{mainthm}, exclude the
spacelike case and the timelike case $\gamma>1$.
It remains to exclude $\gamma<-1$ and $\gamma=1$.

Assume first that $\gamma<-1$. Since $S$ and $S'$ are comparable
and every spacelike hyperplane containing either string intersects
the other, Proposition \ref{all-separators} applies. Choosing the
time orientation so that $f-e$ is future-directed, we obtain
$S'\succ S$. This contradicts inseparability.

Assume now that $\gamma=1$. Since $e$ and $f$ are linearly
independent, Lemma \ref{positive-null} gives a spacelike
hyperplane containing one string and disjoint from the other.
This contradicts the incidence property established above. Thus, $W$ is degenerate with $\gamma=-1$.

\end{proof}

Theorem~\ref{exceptional-direction} concerns the
failure of separation in both possible time orientations.
It is important to distinguish this situation from
the obstruction to separation in a prescribed causal
order, characterized in
Theorem~\ref{oriented-separation}.

In this connection, it is instructive to compare
Examples~\ref{asymmetric-separation}
and~\ref{deg-counter}. In both examples the string
directions are the same, namely, $e=(0,1,0,0)$ and
$f=(-1,1,1,0)$. Consequently, the cone $C$ of
difference directions is also the same. In particular,
in both examples we have $S'\later S$ and
$S'\not\succ S$.

The difference between the two configurations lies
entirely in the relative position of their endpoints.
In Example~\ref{asymmetric-separation}, the strings
are causally disjoint and the reverse ordering can
be realized by a spacelike separating hyperplane.
In Example~\ref{deg-counter}, however, $S'$ intersects
the chronological future of $S$, so that the reverse
ordering is no longer admissible. Consequently, the
strings are inseparable by spacelike hyperplanes in
either time orientation.

These two examples illustrate the distinct roles
played by $\Delta+C$ and $C$ in
Theorem~\ref{oriented-separation}. While the former
determines which geometric time orderings are
admissible, the latter determines which of the
admissible orderings can be realized by spacelike
separating hyperplanes.

\begin{comment}
    Theorem \ref{exceptional-direction} concerns the failure of separation
in both possible time orientations. It is important
to distinguish this situation from the obstruction
to separation in a particular prescribed causal
order, which was characterized in Section
\ref{sec3.1}.

In this latter problem, one may also ask whether
the obstruction disappears if null separating
hyperplanes are admitted, as suggested in the
discussion following Lemma 2.2 of
\cite{CardosoMundVarilly2018}. The following
construction shows that allowing null hyperplanes
does not, in general, suffice to realize every
admissible causal order by strict separation.
\color{black}

 \color{red} Take $x=(0,0,0,0)$, $e=(0,1,0,0)$, $f=(-1,1,1,0)$ and $\Delta=(0,0,0,1)$. Every difference is spacelike, since $(\Delta+sf-te)^2=-(s-t)^2-1$. Nevertheless, any nonzero future causal normal placing $S'$ strictly above $S$ would satisfy $u\cdot f\geq0\geq u\cdot e$ and $u\cdot\Delta>0$. Thus $u\cdot(f-e)\geq0$. Since $f-e$ is past null, equality is forced and $u$ is proportional to $e-f$. This gives $u\cdot\Delta=0$, a contradiction.  The reverse order does admit a strict spacelike separator.
Indeed, for $u=(1,0,0,1/2)$ we have $u\cdot z=0$ on $S$ and
$u\cdot(y+sf)=-1/2-s$ on $S'$. Thus $u\cdot z=-1/4$
separates the strings with $S$ above $S'$. The obstruction in
this example concerns the prescribed order.\color{black}
\end{comment}

In \cite{CardosoMundVarilly2018}, the author together with Mund and Várilly observed that the set of incomparable pairs contains a nonempty open subset. In the next section we give an explicit proof and determine the entire interior of the set of incomparable pairs. In particular, the full set of incomparable pairs is not open.

By Lemma \ref{timelike-increments}, incomparable nonintersecting strings
necessarily have a timelike direction plane. Thus the incomparable
configurations covered by Theorem~\ref{incidence-thm} occur in its
$e\cdot f>1$ regime. Even in this regime, incomparability need not
involve timelike differences, as Example \ref{null-only-incomparability}
shows.

In order to present most of our results so far in a diagram, for convenience, we introduce the following notation. For two
nonintersecting, noncollinear spacelike strings let
\begin{itemize}
    \item $\mathsf{C}$: the strings are causally comparable,
    \item $I_2^\later$: the strings are causally incomparable,
    \item $I_2^\succ$: the strings are inseparable by spacelike hyperplanes,
    \item $\mathsf{H}$: there exists a spacelike hyperplane containing
    one of the strings and disjoint from the other,
    \item $\mathsf{P}$: there exists a spacelike hyperplane separating
    the two strings,
    \item $\mathsf{M}$: every spacelike hyperplane containing either
    string intersects the other,
    \item $\mathsf{G}$: $ W=\spn\{e,f\}$ is a spacelike two-plane, or $e\cdot f\geq1$.
\end{itemize}

\suppressfloats[t]

\subsection{The interior of the incomparable configurations}\label{sec3.3}

The preceding sections have established that
comparability, separability and universal incidence
are geometrically distinct properties of pairs
of spacelike strings. From the point of view of
the motivation presented in the introduction,
however, the existence of configurations exhibiting
these distinctions is not by itself sufficient.
It is also necessary to understand their stability
under perturbations of the localization variables.

In particular, an obstruction confined to a subset
with empty interior is of a different nature,
from the point of view of distribution theory,
from an obstruction occurring on an open subset
of configuration space. We therefore investigate
the interiors of the sets of incomparable and
inseparable configurations, as well as the
topological size of the set on which comparability
and separability disagree.

The distinction between null and timelike
differences, investigated in Section \ref{sec3.2},
will play an essential role in what follows.

\begin{prop}\label{open-incomp}
    Let $\mathcal{C}_2:=\{(x,e;y,f)\in(\mathcal{M}\times H)^2: S_{x,e}\cap S_{y,f}=\varnothing \}$ be the configuration space of two nonintersecting strings and $I_2^{\later}\subset \mathcal{C}_2$ be the subset of incomparable strings. Then $I_2^{\later}$ contains a nonempty open subset of $\mathcal{C}_2$, with its relative topology inherited from $(\mathcal{M}\times H)^2$.
\end{prop}

    \begin{proof}
Choose the pair of strings $S_1=x_1+[0,\infty)e_1$ and $S_2=y_1+[0,\infty)f_1$, where
\begin{equation*}
 x_1=(0,0,0,0),\quad e_1=(0,1,0,0),\quad
 y_1=\left(-1,4,0,\frac12\right),\quad
 f_1=\left(\frac34,-\frac54,0,0\right).
\end{equation*}
Since $e_1^2=f_1^2=-1$ and the fourth coordinates of the strings differ, these are nonintersecting spacelike strings. Moreover, choosing $t_-=4$, $s_-=0$, $t_+=2/3$, and $s_+=8/3$, we obtain
\begin{equation*}
 v_+:=(y_1+s_+f_1)-(x_1+t_+e_1)=\left(1,0,0,\frac12\right)\in\mathcal{T}^+,
\end{equation*}
\begin{equation*}
 v_-:=(y_1+s_-f_1)-(x_1+t_-e_1)=\left(-1,0,0,\frac12\right)\in\mathcal{T}^-.
\end{equation*}
Thus the strings are incomparable, with timelike differences of both time orientations. Since $\mathcal{T}^+$ and $\mathcal{T}^-$ are open subsets of $\mathbb{R}^{1,3}$, the product $\mathcal{T}^+\times \mathcal{T}^-$ is an open subset of $\mathbb{R}^{1,3}\times\mathbb{R}^{1,3}$. Keeping the parameters $t_\pm,s_\pm$ fixed, define $\Phi: \mathcal{C}_2\longrightarrow
\mathbb{R}^{1,3}\times\mathbb{R}^{1,3}$ by

\begin{equation*}
    \Phi(x,e,y,f)
=
\left(
(y+s_+f)-(x+t_+e),
\,
(y+s_-f)-(x+t_-e)
\right).
\end{equation*}

Since $\Phi$ is continuous with $\Phi(x_1,e_1,y_1,f_1)=(v_+,v_-)\in \mathcal{T}^+\times \mathcal{T}^-$, $U:=\Phi^{-1}(\mathcal{T}^+\times \mathcal{T}^-)$ is an open neighborhood of $(x_1,e_1,y_1,f_1)$ in $\mathcal{C}_2$.

Finally, let
$(x,e,y,f)\in U$. By definition of $U$, $(y+s_+f)-(x+t_+e)\in\mathcal{T}^+$ and $(y+s_-f)-(x+t_-e)\in\mathcal{T}^-$. Therefore, since $x+t_-e, x+t_+e\in x+[0,\infty)e:=S_{x,e}$ and $y+s_-f, y+s_+f\in y+[0,\infty)f:=S_{y,f}$, the strings $S_{x,e}$ and $S_{y,f}$ remain incomparable. Thus $U\subset I_2^{\later}$ and consequently, $I_2^{\later}$ contains a nonempty open subset of $\mathcal{C}_2$.

Moreover, let $(x,e;y,f)\in I_2^{\later}$. By
Lemma~\ref{timelike-increments}, $W:=\spn\{e,f\}$
is timelike. If $y-x\in W$, the supporting lines meet at a point
$a$ outside one of the strings, say $a\notin S_{y,f}$. Since $W$ is timelike,
any spacelike hyperplane $\Sigma\supset S_{x,e}$ satisfies
$\Sigma\cap(y+\mathbb{R}f)=\{a\}$. Thus $\Sigma\cap S_{y,f}=\varnothing$,
contrary to Lemma~\ref{incomp-nohyp}. Hence
\begin{equation*}
I_2^{\later}\subset
V:=\bigl\{(x,e;y,f)\in(\mathcal{M}\times H)^2 :
e,f,y-x \text{ are linearly independent}\bigr\}
\subset\mathcal{C}_2.
\end{equation*}
Since $V$ is ambient open, so is $U=U\cap V$, and
$\operatorname{Int}_{\mathcal{C}_2} I_2^{\later}
=\operatorname{Int}_{(\mathcal{M}\times H)^2} I_2^{\later}$.

\end{proof}

Timelike differences of both orientations thus give a sufficient
condition for stability. To prove necessity, we use the inequality
from Lemma~\ref{timelike-entry} to perturb an incomparable pair
that meets one of the oriented causal cones only along its null
boundary. 

\begin{prop}\label{interior-incomparability}

Let $\mathcal{C}_2$ and $I_2^{\later}$ be as in Proposition~\ref{open-incomp}. Then
\begin{equation}\label{eq:interior-incomparability}
\operatorname{Int}_{\mathcal{C}_2}I_2^{\later}
=
\left\{
(x,e;y,f)\in\mathcal{C}_2:
\begin{array}{l}
S_{y,f}\cap\mathcal{T}^+(S_{x,e})\neq\varnothing,\\
S_{y,f}\cap\mathcal{T}^-(S_{x,e})\neq\varnothing
\end{array}
\right\}.
\end{equation}
In particular, an incomparable configuration which meets one oriented
causal cone only through null differences is not an interior point
of $I_2^{\later}$ in $\mathcal{C}_2$.
\end{prop}

\begin{proof}
If both time cones are intersected, fix parameters realizing an FDT
difference and a PDT difference. By continuity, these same parameters
continue to give timelike differences of the respective orientations
in a sufficiently small relative neighborhood in $\mathcal{C}_2$, as in
Proposition~\ref{open-incomp}. Hence the configuration belongs to
$\operatorname{int}_{{\mathcal{C}_2}}I_2^{\later}$.

Conversely, suppose $(x,e;y,f)\in I_2^{\later}$ and one time cone is not
intersected. Choose a null difference $v_\pm$ of that orientation.
By Lemma~\ref{timelike-entry} and its proof, $v_\pm^2=0$ and $s_\pm(v_\pm\cdot f)=t_\pm(v_\pm\cdot e)=0$ give $v_\pm\cdot\Delta=0$, so $ v_\pm\cdot(\Delta+sf-te)\leq0$ for every $s,t\geq0$. Let $u$ be timelike with the same orientation as $v_\pm$, so
$v_\pm\cdot u>0$, and replace $y$ by $y_\varepsilon:=y-\varepsilon u$,
where $\varepsilon>0$. Then
\begin{equation*}
 v_\pm\cdot[(y_\varepsilon+sf)-(x+te)]
 \leq-\varepsilon(v_\pm\cdot u)<0\qquad\forall s,t\geq0.
\end{equation*}
This excludes every causal difference of the chosen orientation,
since causal vectors of the same orientation have nonnegative inner
product. It also excludes a zero difference. Thus the perturbed
strings are nonintersecting and comparable. As $\varepsilon\to0$,
these configurations in $\mathcal{C}_2\setminus I_2^{\later}$ converge to $(x,e;y,f)$.
Therefore the original configuration is not an interior point of $I_2^{\later}$.
\end{proof}

Proposition \ref{interior-incomparability} characterizes precisely the
incomparable configurations that remain incomparable
under sufficiently small perturbations of the
strings. Since incomparability implies inseparability,
the interior of the former set is necessarily
contained in the interior of the latter.

The remaining question is whether the additional
configurations arising from the distinction between
comparability and separability can enlarge this
interior. By Theorem \ref{exceptional-direction}, such configurations
necessarily have a degenerate direction plane
with $e\cdot f=-1$. The following result shows that
this additional geometric obstruction is
topologically small.

\begin{cor}\label{equal-int-nodense}
Let $I_2^{\later}$ and $I_2^{\succ}$
denote, respectively, the sets of nonintersecting
incomparable pairs and nonintersecting pairs inseparable
by spacelike hyperplanes. Then
\begin{equation}\label{eq:equal-interiors}
\operatorname{Int}_{\mathcal{C}_2}I_2^{\later}
=
\operatorname{Int}_{\mathcal{C}_2}I_2^{\succ},
\end{equation}
where interiors may be taken either in
$(\mathcal{M}\times H)^2$ or relative to the subspace
of nonintersecting pairs. Moreover, the set $E:=I_2^{\succ}\setminus I_2^{\later}$ of
comparable but inseparable pairs is nowhere dense in $\mathcal{C}_2$.
\end{cor}

\begin{proof}
Since separation by a spacelike hyperplane implies
comparability, $I_2^{\later}\subset I_2^{\succ}$ and hence $\operatorname{Int}_{\mathcal{C}_2}I_2^{\later}
\subset
\operatorname{Int}_{\mathcal{C}_2}I_2^{\succ}.$
%\begin{equation*}
%\operatorname{Int}_{\mathcal{C}_2}I_2^{\later}
%\subset
%\operatorname{Int}_{\mathcal{C}_2}I_2^{\succ}.
%\end{equation*}

To prove that $E$ is nowhere dense in $\mathcal{C}_2$, it suffices
to show that every open neighborhood of a point of $E$ contains
a nonempty open set of separable pairs. Fix a pair in $E$. By Theorem~\ref{exceptional-direction},
its directions satisfy $e\cdot f=-1$ and are
linearly independent. Thus $k:=f-e$ is nonzero
and null, with $k\cdot e=0$.

Choose a timelike vector $a\in e^\perp$ with the
same time orientation as $k$, and define
\begin{equation*}
N_\varepsilon
:=
\sqrt{1+2\varepsilon\,k\cdot a-\varepsilon^2a^2},
\qquad
f_\varepsilon:=\frac{f-\varepsilon a}{N_\varepsilon}.
\end{equation*}
For sufficiently small $\varepsilon>0$, we have
$N_\varepsilon>1$, and
\begin{equation*}
f_\varepsilon^2=-1,\qquad
e\cdot f_\varepsilon=-\frac1{N_\varepsilon}\in(-1,0).
\end{equation*}
Consequently,
$W_\varepsilon:=\spn\{e,f_\varepsilon\}$
is spacelike.

Choose $\Delta_\varepsilon\to\Delta$ with
$\Delta_\varepsilon\notin W_\varepsilon$, and set
$y_\varepsilon=x+\Delta_\varepsilon$.
The strings $S=x+[0,\infty)e$ and $S'_\varepsilon=y_\varepsilon+[0,\infty)f_\varepsilon$ are nonintersecting, since an intersection would imply
$\Delta_\varepsilon\in W_\varepsilon$.

Let $U:=\{(x,e;y,f)\in\mathcal{C}_2:|e\cdot f|<1\}$.
Every pair in $U$ has a spacelike direction plane and is therefore
separable by Lemma~\ref{rcase} and Proposition~\ref{mainthm}.
The set $U$ is open in $\mathcal{C}_2$ and disjoint from $E$.  The perturbed pairs belong to $U$ and converge to the chosen
point of $E$. Hence every relative open neighborhood $O$ of that
point contains the nonempty open set $O\cap U$ of separable pairs.
In particular, $E\subset\partial_{\mathcal{C}_2}U$. The boundary
of the open set $U$ is closed and has empty interior, so $E$ is
nowhere dense in $\mathcal{C}_2$. 

The same approximation shows that no point of $E$ is
interior to $I_2^{\succ}$ in either topology. Thus $\operatorname{Int}I_2^{\succ}$ is
an open subset of $I_2^{\later}$, which proves the reverse inclusion
of interiors.

\end{proof}

The previous results reveal a fundamental
distinction between the geometric disagreement
of the two ordering notions and their common
failure. Although comparability and separability
are not equivalent for spacelike strings, the
configurations on which they disagree form a
nowhere dense subset of configuration space.
In contrast, their common failure persists on
a nonempty open subset, whose geometric
characterization is given by Proposition \ref{interior-incomparability}.

Thus, replacing comparability by separability
does not change the interior of the set of
configurations for which geometric ordering
fails. In particular, the obstruction occurring
on open subsets of configuration space cannot
be removed merely by choosing one of these
two notions in place of the other.

\begin{figure}[htbp]
    \centering
    \includegraphics[width=\textwidth]{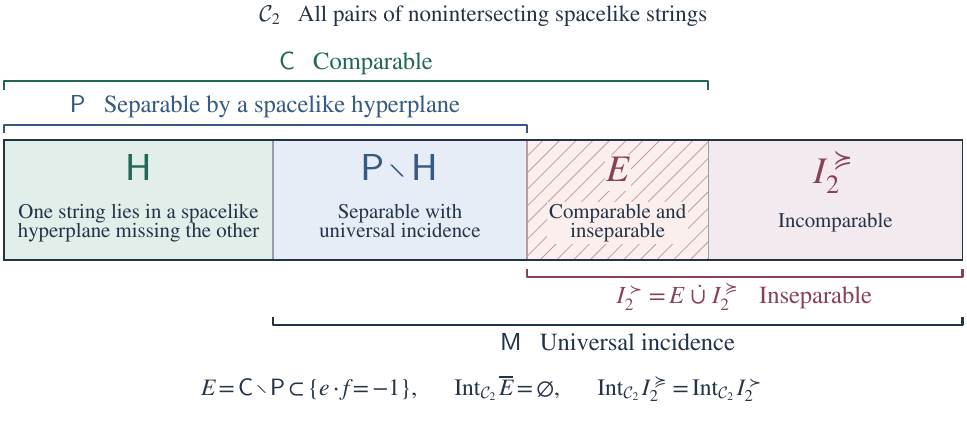}
    \caption{The four cells partition the space $\mathcal{C}_2$ of
nonintersecting pairs. The hatched cell
$E=\mathsf{C}\setminus\mathsf{P}$ consists of comparable but
inseparable pairs. It is nonempty, lies in $\{e\cdot f=-1\}$,
and is nowhere dense in $\mathcal{C}_2$. Disjoint collinear
strings belong to $\mathsf{P}\setminus\mathsf{H}$. A spacelike
hyperplane transverse to their supporting line can separate them
through the gap between their endpoints, while every hyperplane
containing either string contains the whole line. The diagram
indicates set membership. Its areas and boundaries have no
topological significance.}
    \label{fig:string-configuration-sets}
\end{figure}

In Figure~\ref{fig:string-configuration-sets} we summarize the relations
on the full space $\mathcal{C}_2$, including collinear pairs.
Here $E=C\setminus P$, and
\begin{equation*}
H\subset P\subset C,\qquad
I_2^{\succ}=E\,\dot\cup\,I_2^\later,\qquad
M=(P\setminus H)\,\dot\cup\,E\,\dot\cup\,I_2^\later,
\end{equation*}
where $\dot\cup$ denotes disjoint union. 

\newpage
\section{Discussion and Outlook}\label{sec4}

In this work we have investigated to what extent the causal ordering of
two nonintersecting spacelike strings can be realized by a single spacelike
hyperplane. We started with the following question. Suppose that $S'$
does not intersect the causal past of $S$. For each $p\in S$ and $q\in S'$
there exists a spacelike hyperplane placing $q$ strictly above it and $p$
strictly below it. Can the same hyperplane be chosen for all $p\in S$
and $q\in S'$?

We have shown that in general the answer is negative. We have also determined precisely
when such a choice is possible. In fact, once $S'\later S$ holds, the
answer depends only on the directions of the strings. By Theorem~\ref{oriented-separation},
$S'\succ S$ if and only if the cone $C=\{sf-te:s,t\geq 0\}$ contains
no nonzero past-directed causal vector. Under the above hypothesis,
any such vector would necessarily be null. Indeed, if $c\in C$ were
past-directed timelike, so would be $\Delta+\lambda c$ for sufficiently
large $\lambda$, contradicting $S'\later S$. Thus, a past-directed null
direction may obstruct separation even though no difference $q-p$
between points of the strings is past-directed causal.

We have shown that such an obstruction may occur
even for causally disjoint spacelike strings
(Example~\ref{asymmetric-separation}). Indeed,
although both geometric time orderings are admissible,
only one of them can be realized by a spacelike
separating hyperplane. Moreover, the obstruction to
realizing the other ordering persists even if null
separating hyperplanes are admitted.

We have also investigated whether two comparable
spacelike strings necessarily admit a spacelike
separating hyperplane in at least one of the two
possible time orientations and answered this question
in the negative. In Example~\ref{deg-counter}, the
null hyperplane $z^0+z^2=1$ passes strictly between
the two strings, whereas no spacelike hyperplane
separates them in either order. Furthermore, we have
proved that comparable but inseparable strings
necessarily have linearly independent directions
satisfying $e\cdot f=-1$
(Theorem~\ref{exceptional-direction}). 

A further question we have addressed concerns the
characterization of incomparability in terms of
the incidence of spacelike hyperplanes with the
two strings. If the
strings are incomparable, every spacelike hyperplane containing either
of them intersects the other. For linearly independent directions with
$e\cdot f>-1$, we have established the converse (Theorem~\ref{incidence-thm}).
For $e\cdot f<-1$, however, we have exhibited a nonempty open set of
configurations for which every such hyperplane intersects the other
string and yet a spacelike hyperplane passes strictly between the two
(Proposition~\ref{all-separators}). For these pairs, no parallel translation of a
separating hyperplane can bring it into a position in which it contains
either string.

From the point of view of the construction of time-ordered products,
it is particularly important to know which of the above obstructions
persist under small perturbations of the localization variables.
In earlier work with Mund and Várilly~\cite{CardosoMundVarilly2018}, we observed that the set
of incomparable pairs has nonempty interior. In the present work we
have determined its entire interior. We have proved that incomparability
persists under sufficiently small perturbations of the endpoints and
directions if and only if $S'$ intersects both the chronological future
and the chronological past of $S$ (Proposition~\ref{interior-incomparability}). In particular,
if an incomparable pair admits only null differences in one of the two
time orientations, an arbitrarily small translation of one of the
strings suffices to restore comparability.

Does the requirement of separation by a spacelike hyperplane enlarge
the open region on which geometric time-ordering fails? We have shown
that it does not. Although comparable but inseparable pairs exist, they
form a nowhere dense subset of $\mathcal C_2$, and we have established
the equality (Corollary~\ref{equal-int-nodense})
\[
 \operatorname{Int}_{\mathcal C_2} I_2^{\later}
 =
 \operatorname{Int}_{\mathcal C_2} I_2^{\succ}.
\]

% Page break for standalone preview only.
%\newpage
The proof of Theorem~\ref{oriented-separation} also suggests how to treat more general
localization regions in Minkowski spacetime. Indeed, for regions
$R_i=B_i+K_i$, with $B_i$ nonempty compact convex sets and $K_i$
finitely generated convex cones, the compact set $B_2-B_1$ takes the
place of the endpoint displacement $\Delta$. If $R_2\later R_1$, the
same argument gives a spacelike separating hyperplane in this order
whenever $(K_2-K_1)\cap\mathcal C^-=\{0\}$. It would be interesting to investigate whether analogous
relations between causal comparability, separability
and hyperplane incidence can be established for these
more general localization regions, making use of the
theory of spacelike support hyperplanes developed
in Lorentzian convex
geometry~\cite{Fillastre2015,FillastreVeronelli2016}.

A further motivation for treating the geometric problem independently
of the fields is the possibility of extending sQFT to curved spacetimes.
The use of semi-infinite geodesics as localization regions on curved
backgrounds was already suggested by Mund~\cite{Mund2007}. To our knowledge,
a general perturbative formulation of sQFT on globally hyperbolic
spacetimes remains to be developed. We believe that the distinction
we have drawn between comparability and separability may simplify the
geometric part of such an extension.

Indeed, the condition that $S'$ avoid the causal past of $S$ makes
sense on any time-oriented spacetime. Moreover, we have expressed the
criterion for stable incomparability entirely in terms of chronological
relations. Its sufficiency carries over to curved spacetimes. Since
the chronological relation is open, the same two pairs of parameter
values continue to give chronological relations of opposite orientations
under small continuous variations of the geodesic rays. Whether the
converse holds in this more general setting remains to be investigated.

The separation problem, on the other hand, requires a replacement for
the affine structure used in Theorem~\ref{oriented-separation}. Consider two disjoint spacelike
geodesic rays in a globally hyperbolic spacetime, each acausal as a
subset of spacetime. By a theorem of Bernal and S\'anchez~\cite[Theorem~1.1]{BernalSanchez2006}, every compact segment of either ray is contained in a
smooth spacelike Cauchy hypersurface. The hypersurface may depend on
the segment. Assuming that $S'\later S$, we would like to determine
under which conditions at infinity a single spacelike Cauchy hypersurface
places the whole of $S'$ to its future and the whole of $S$ to its past.

Finally, let us return to the problem that motivated this work.
A test function can be supported entirely in the open set characterized
in Proposition~\ref{interior-incomparability}. If two prescriptions for the time-ordered product
of string-localized Wick monomials disagree on such a test function,
no subsequent extension across the large string diagonal can remove
this discrepancy. For linear free fields we overcame the geometric
obstruction by string chopping \cite{CardosoMundVarilly2018}. For general Wick monomials the
corresponding problem remains open. In this connection, it is important
to distinguish the problem of prescribing the product while the strings
are still disjoint from that of controlling the short-distance
singularities of the propagators investigated in~\cite{Gass2022}.

At higher orders of the Epstein--Glaser induction, the
corresponding geometric problem is to determine when a
family of strings admits a partition into two nonempty
subfamilies, one of which avoids the causal past of the
other. Since the existence of such a partition is
entirely determined by the pairwise causal relations
among the strings, the analysis developed here provides
the geometric foundation for the study of configurations
involving arbitrarily many strings. For two strings we
have determined precisely where the impossibility of
such a partition persists under perturbations and,
consequently, where a prescription for the time-ordered
product must draw on information beyond causal
factorization of the complete strings.

\section*{Acknowledgements}

The author is grateful to Jens Mund for fruitful discussions
on string-localized quantum field theory.
The author also wishes to thank Carlos A. Hernaski,
Francisco D.G.O. Figueiredo, and Bruno F. Rizzuti for
carefully reading an earlier version of the manuscript
and providing valuable comments and suggestions.
Special thanks are extended to Orimar A. Battistel for his constant encouragement.

\section*{Declarations}

\noindent\textbf{Funding.}
No specific funding was received for this research
or for the preparation of this manuscript.

\medskip
\noindent\textbf{Competing interests.}
The author declares no competing financial or
non-financial interests.

\medskip
\noindent\textbf{Data availability.}
No research datasets were generated or analysed
in this work.

\medskip
\noindent\textbf{Ethics approval.}
Not applicable. This work did not involve human
participants or animals.

\medskip
\noindent\textbf{Consent to participate.}
Not applicable.

\medskip
\noindent\textbf{Consent for publication.}
Not applicable.

\medskip
\noindent\textbf{Author contributions.}
The author is responsible for the conception of
the work, the mathematical analysis, and the
preparation and revision of the manuscript.

\medskip
\noindent\textbf{AI-use statement.}
ChatGPT was used as an auxiliary editorial tool assisting with language editing, refinement of the exposition, critical review of mathematical arguments and preparation of code for illustrative figures. The author has reviewed and verified the resulting material and takes full responsibility for the scientific content of the manuscript.

\end{document}